\documentclass{jfm}
\usepackage{graphics}
\usepackage{amssymb}
\usepackage{amsmath}
\usepackage{xcolor}
\usepackage{tikz}
\usepackage{pgfplots}
\pgfplotsset{compat=newest}
\usepackage{rotating}

\usepackage{calrsfs}
\DeclareMathAlphabet{\pzccal}{OMS}{zplm}{m}{n}

\usepackage{caption}
\usepackage{subcaption}

\usepackage{lscape}

\shorttitle{Turbulent Round Jet}
\shortauthor{Nadeem Malik and Fazle Hussain}

\title{Turbulent round jet theory via Lie Symmetry Analysis}

\author{Nadeem A. Malik
  \corresp{\email{nadeem.malik@ttu.edu; nadeem\_malik@cantab.net}}
  and Fazle Hussain}

\affiliation{Department of Mechanical Engineering, Texas Tech University, Lubbock, TX 79409, USA}

\begin{document}

\maketitle

\begin{abstract}
Generalizing the classical boundary-layer approximation, we develop a non-isobaric theory of incompressible turbulent round jets (TRJs), showing that a small spread rate does not enforce isobaric flow. Retaining radial normal-stress gradients  produces an internal static-pressure deficit whose integral over the entire cross-sectional area leads to downstream momentum-flux growth ($J_T(x) \sim x^{n_q}$ with $0 < n_q \ll 1$). Some streamwise gradient terms in the momentum equations, neglected in classical theory, are also found to be non-negligible. Lie symmetry analysis (LSA) yields partially self-preserving solutions characterized by a centerline velocity decay exponent $n_U = n_a - n_q/2$ and superlinear spreading $b(x) \sim x^{n_a}$ ($1.125 \lesssim n_a \lesssim 1.30$), where the gross idealization of isobaric jet flow yields $n_a = 1, n_q = 0$. Within this framework, partial self-preservation holds only across an intermediate-asymptotic $x$-range ($60  \lesssim x \lesssim 200$), bounded below by the onset of second-order stress similarity ($x_{\mathrm{psp}} \approx 60$), and above by a breakdown scale ($x_{\mathrm{max}} \sim 200$) where growing radial inertia and superlinear spreading invalidate the boundary-layer approximation. Analytical profiles with an eddy-viscosity parameter ($C \approx 0.6$--$0.8$) closely match experimental scaling for mean velocity ($x^{-1.15}$), pressure deficit ($x^{-2.30}$), and Reynolds shear stress ($x^{-2.00}$). While initial nozzle conditions strongly influence near- and intermediate-field development, far-field turbulence ($x > 60$)---such as turbulence intensity plateaus and scaling exponents---is governed primarily by facility conditions (ambient turbulence and vorticity, etc.), motivating new extended-domain experiments, numerical simulations, and non-intrusive diagnostics for high Reynolds number jets.
\end{abstract}

\begin{keywords}
Authors should not enter keywords on the manuscript, as these must be chosen by the author during the online submission process and will then be added during the typesetting process (see http://journals.cambridge.org/data/\linebreak[3]relatedlink/jfm-\linebreak[3]keywords.pdf for the full list)
\end{keywords}

 
\section{Introduction}\label{sec:TRJ}
Turbulent shear flows are prevalent in nature and technology. The analytical description of shear turbulence originated with Boussinesq's eddy viscosity concept~\citep{BOU1877} and Reynolds' decomposition~\citep{REY1895}. Predictive theory began only in 1925 when Prandtl~\citep{PRTL1925} introduced his mixing-length hypothesis. Thereafter, Tollmien~\citep{Toll1926} and Schlichting~\citep{SCL1933} established scaling solutions for turbulent jets.

A major challenge in turbulence research is developing viable theories for canonical turbulent shear flows --- such as jets, wakes, mixing layers, channel and pipe flows, and boundary layers --- and their characterization via scaling laws and possible flow invariances.  Here we focus on turbulent round jets. Currently, there remains no consensus on fundamental flow measures such as the momentum flux,  spread rate, turbulent kinetic energy decay rate, entrainment rate, self-preservation, Reynolds shear stress, and pressure. 

In turbulent round jets (TRJs), for example, despite numerous theoretical \citep{SCH1985, BAL2012}, experimental \citep{WF69, HH1982, QN06, FEL2009b}, and numerical \citep{BOR1998, SHI2017, NGU2024, REN2023} studies, significant discrepancies between theoretical predictions and experimental observations persist, clouding our understanding of TRJ physics. Furthermore, substantial variations exist within experimental and simulation datasets themselves. However, experimental and numerical data do not differ systematically, though most simulations are performed at relatively low Reynolds numbers. These discrepancies likely stem from several factors: experimental design, domain size and shape, environmental conditions, and the flow's sensitivity to initial and boundary conditions (side and exit), jet meandering, etc.---the influences of which remain poorly understood and vary widely across different studies. Moreover, many DNS studies use idealized, non-confining boundary conditions and lack  facility recirculating backflow, often in limited downstream domains or at moderate Reynolds numbers; distinctions between these setups and real laboratory environments are examined in \S~3.1 and \S~4.

Here, we investigate turbulent round (axisymmetric) jets to formulate a non-classical theoretical framework that systematically accounts for previously neglected streamwise and transverse stress gradients alongside non-isobaric momentum balances.

Henceforth, dimensional quantities will possess the superscript $^*$, e.g. $x^*$ , while scaled quantities will not, e.g. $x$.

\begin{figure}
  \centering
  \includegraphics[width=12cm]{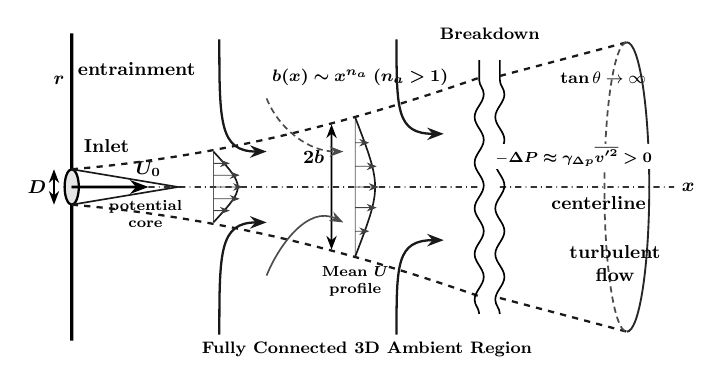}
  \caption{Schematic of mean flow development and streamlines in a turbulent round jet (TRJ) in scaled (kinematic) variables, illustrating the geometrical framework of the non-isobaric model. Labeled features include the inlet of diameter $D$, the potential core, ambient fluid entrainment across the fully connected 3D ambient region, the mean streamwise velocity profile $U$, and the jet full-width $2b$ with centerline coordinate $x$ and radial coordinate $r$, together with superlinear spreading $b(x) \sim x^{n_a}$ ($n_a > 1$) up to boundary-layer breakdown and divergence ($\operatorname{tan}\theta \to \infty$) for $x \gtrsim x_{\mathrm{max}} \sim 200$. The sketch highlights how transverse turbulence sustains an internal static pressure deficit ($-\Delta P \approx \gamma_{\Delta p}\,\overline{v'^2} > 0$) that acts as a continuous longitudinal source driving downstream momentum flux growth.}
  \label{fig:1}
\end{figure}

\begin{figure}
  \centerline{\includegraphics[width=11cm]{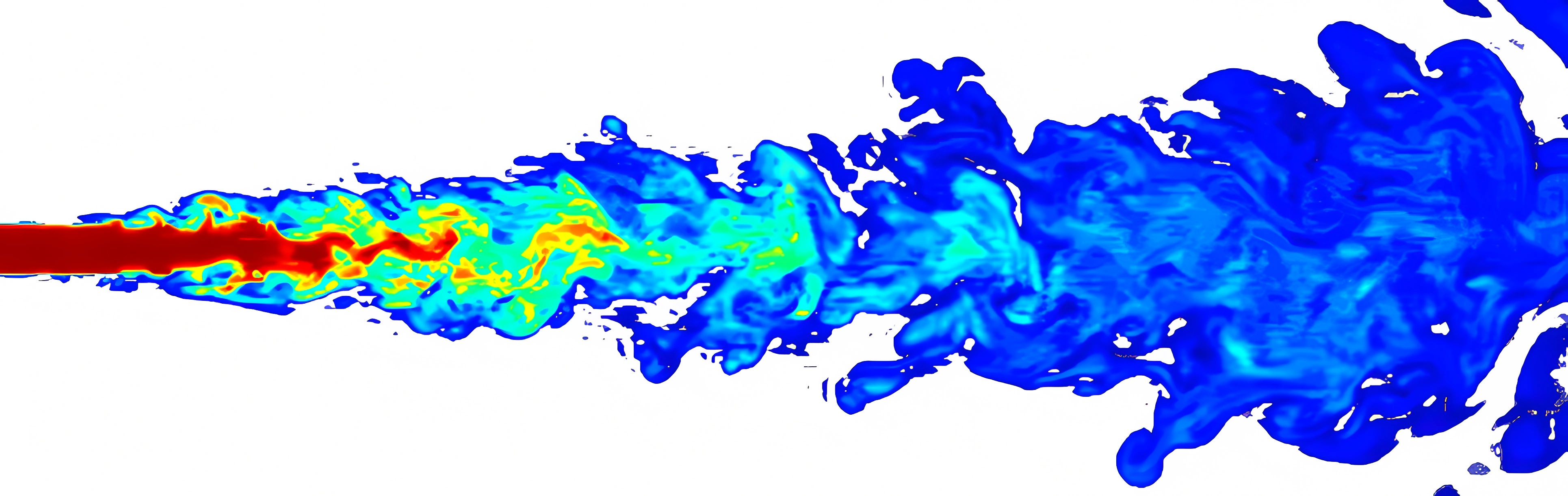}}
\caption{Instantaneous meridional-plane snapshot from a Large Eddy Simulation (LES) of a turbulent round jet, showing contours of a passive diffusing scalar from high (red) in the jet core to low (blue) in the ambient and approximate velocity magnitude. The scalar field illustrates shear-layer spreading, entrainment of ambient fluid, and turbulent mixing structures across the plane. Image courtesy of the Turbulence Analysis and Simulation Center (TASC), Lawrence Livermore National Laboratory.}
\label{fig:2}
\end{figure}

The round jet with steady bulk velocity $U^*_0$ enters a domain of the same fluid normal to a flat wall at $x^*=0$ through a circular hole of diameter $D^*$, as qualitatively sketched in figure~\ref{fig:1}. The axisymmetric coordinates, ${\boldsymbol x}^*=(x^*,r^*,\theta^*)$, respectively denote the streamwise, radial, and azimuthal directions. $\nu^*$ is the kinematic viscosity, and $Re=U^*_0D^*/\nu^*$ is the Reynolds number. The broader flow field characteristics are illustrated in the Large Eddy Simulation snapshot of figure~\ref{fig:2}.

Most jet theories assume free jets---lacking any confining boundaries in $x^{*}$ and $r^{*}$—and presume that strictly irrotational external fluid is entrained into the shear layer. In practice, this is an idealization; a portion of the entraining flow consists of ambient backflow recirculated from downstream regions of the jet, rendering it weakly turbulent \citep[see e.g.,][]{CRAYA1955}. Although classical frameworks typically ignore this inherent turbulence, it could be dynamically significant. A common mitigation strategy is to introduce a co-flow across the entrance plane at the jet inlet. Furthermore, the surrounding circular boundary at a large radial distance can be rendered porous, though specifying the exit boundary condition far downstream remains challenging.

As the density is constant in the entire domain, for convenience we work in terms of kinematic quantities. For example, we designate the kinematic pressure (or just ‘pressure’ for short) to be $p=$pressure/density.

The Reynolds decomposition of the flow is ${\bf u}^*(x^*,r^*,\theta^*,t^*)={\bf U}^*(x^*,r^*)+{\bf u}'^*(x^*,r^*,\theta^*,t^*)$, where ${\bf u}^*(x^*,r^*,\theta^*,t^*)=\langle u^*,v^*, w^*\rangle(x^*,r^*,\theta^*,t^*)$ is the instantaneous velocity field, ${\bf U}^*(x^*,r^*)=\langle U^*,V^*,0\rangle (x^*,r^*)$ is the mean velocity field with $U^*=\overline{u^*}$, $V^*=\overline{v^*}$, and $\overline{W^*}=\overline{w^*}=0$, where the overbar denotes the average in time and in $\theta^*$ because of the assumed axisymmetry of the mean flow. ${\bf u}'^*(x^*,r^*,\theta^*,t^*)$ is the fluctuating velocity field, with $\overline{u'^*}=\overline{v'^*}=\overline{w'^*}=0$. The centerline streamwise mean velocity is $U^*_c (x^*)= U^*(x^*,r^*=0)$. Similarly, the pressure field is $p^*(x^*,r^*,\theta^*,t^*) =P^*(x^*,r^*)+p'^*(x^*,r^*,\theta^*,t^*)$, where $P^*(x^*,r^*)=\overline{p^*}$ is the mean pressure field, $p'^*(x^*,r^*,\theta^*,t^*)$ is the fluctuating pressure field with $\overline{p'^*}=0$, and $P^*_c(x^*)=P^*(x^*,0)$.

A commonly used characteristic length, the jet half-width, $b^*$, at any $x^*$, is defined as the radial distance from the centerline to where the mean streamwise velocity is half the centerline velocity. Mathematically, this is defined implicitly through $U^*(x^*,b^*) = U^*(x^*,0)/2$.

A turbulent free shear flow exhibits \textit{global} (complete) self-preservation if all statistical metrics---encompassing time-averaged profiles of all turbulence moments ($U$, $V$, $u_{\mathrm{rms}}$, $-\overline{u'v'}$, $\overline{u'^3}$, etc.), the static pressure difference $\Delta P=P-P_\infty$ (with $-\Delta P>0$ denoting the pressure deficit), and multi-point correlations---collapse onto invariant similarity profiles under a unified set of characteristic scales. In contrast, \textit{partial} self-preservation (PSP) arises when similarity is admitted by the governing equations only up to lower-order moments (such as mean fields $U, V$, $\Delta P$, and second-order Reynolds stresses $-\overline{u_i'u_j'}$), leaving higher-order moments or dissipative scales unscaled. Finally, flows exhibit \textit{local} self-preservation when empirical profiles appear to collapse using local characteristic scales over a restricted $x$-range, even though the governing equations do not admit formal self-similar solutions.

The downstream evolution of a TRJ has historically been partitioned into three canonical zones \citep{BAL2012}: the near field ($0 \le x^*/D^* \lesssim 7$) encompassing the potential core; an intermediate transition region ($7 \lesssim x^*/D^* \lesssim 70$); and the far-field regime ($x^*/D^* \gtrsim 70$). However, these demarcations have remained empirical, lacking an underlying analytical justification derived from the governing equations. While classical theory asserts that a single, universal self-preserving state is approached asymptotically at downstream infinity, extensive empirical surveys \citep{GEO1989,BAL2012} demonstrate that similarity is achieved hierarchically: mean velocity fields collapse early ($x^*/D^* \approx 20$--$30$), whereas second-order turbulent stresses and pressure deficits lag substantially, establishing a coupled partially self-preserving regime only beyond an empirical onset location we identify as $x_{\mathrm{psp}} \approx 60$ (see \S~4.2).

Here, Lie Symmetry Analysis (LSA) provides the necessary analytical foundation proving that global self-preservation is broken whenever the jet exhibits non-zero momentum flux growth ($n_q > 0$) or superlinear spreading ($n_a > 1$). In doing so, LSA establishes the existence of PSP regimes and, together with the transverse momentum balance, determines the physical mechanism governing the spatial extent of the intermediate-asymptotic PSP regime ($60 \lesssim x \lesssim 200$) and its breakdown into the far field ($x \gtrsim x_{\mathrm{max}} \sim 200$). Here, $x_{\mathrm{max}} \sim 200$ marks the streamwise location beyond which superlinear spreading and growing radial inertia break down the boundary-layer approximation, ending the PSP regime and leading the flow to depart from jet-like characteristics.

We define the (kinematic) mass flux $Q_m$, at any streamwise location, to be 
\begin{eqnarray}
    Q_m &=& \frac{2\pi}{Q^*_0}\int_{0}^{\infty} U^*(x^*,r^*) r^*dr^* \label{I3}
\end{eqnarray}
where $Q^*_0= 2\pi\int_0^{\infty} U^*(0,r^*) r^*dr^*$ is the inlet mass flux. 

We define three (kinematic) streamwise momentum fluxes at any downstream location: the total kinetic momentum flux $J_T$, the momentum flux of the mean flow $J_U$, and the turbulent momentum flux $J_u$:
\begin{align}
  J_U &\equiv \frac{2\pi}{J^*_{T0}}\int_{0}^{\infty} U^{*2}(x^*,r^*) r^*\,\mathrm{d}r^*, \label{I4a}\\
  J_u &\equiv \frac{2\pi}{J^*_{T0}}\int_{0}^{\infty} \overline{u'^{*2}}(x^*,r^*) r^*\,\mathrm{d}r^*, \label{I4b} \\
  J_T &\equiv \frac{2\pi}{J^*_{T0}}\int_{0}^{\infty} (U^{*2}+\overline{u'^{*2}})(x^*,r^*) r^*\,\mathrm{d}r^* = J_U(x^*)+J_u(x^*), \label{I4c}
\end{align}
where $J^*_{T0} = 2\pi\int_{0}^{\infty} (U^{*2}+\overline{u'^{*2}})(0,r^*) r^*\,\mathrm{d}r^*$ is the inlet total momentum flux. Here, $J_T$ denotes the combined mean and turbulent velocity fluxes; the cross-sectional static pressure is treated separately as an integrated source term rather than incorporated into the definition of $J_T$. Because $U^{*2}\gg \overline{u'^{*2}}$, we have $J_U\gg J_u$. While classical theory assumes an isobaric flow with invariant $J_T$, in our framework the non-zero internal pressure deficit acts as a continuous longitudinal source, driving the downstream spatial evolution of $J_T(x^*)$.

We formulate a more physically complete TRJ theory by systematically retaining critical transport gradients in the momentum balance equations and posing an evolution model for momentum flux growth (which we show in \S~2 is not invariant). Then, Lie Symmetry Analysis (LSA), applied to the governing equations, predicts the general form of the streamwise variations of key jet measures as functions of two fundamental scaling exponents called $n_a$ and $n_q$ -- where $n_a$ is the exponent of jet half-width growth, and $n_q$ is the exponent of the momentum flux growth -- see \S~3.1. The scaling laws of other measures follow once these exponents have been evaluated from data.

The rest of the paper is organized as follows. In \S~2, we identify some of the unresolved problems in current jet theories and establish a condition on momentum flux that all jets must satisfy. In \S~3, we apply LSA to the TRJ equations to derive new scaling laws. Predictions, validations, and other results from our theory are compared against experimental and numerical data in \S~4. Our findings are summarized and discussed in \S~5.


\section{Abandoning the classical boundary layer approximation}\label{sec:BL}
In classical analysis, incompressible round laminar and turbulent jets are assumed to be thin with respect to the streamwise distance $x^*$ ---that is, the jet half-width $b^*(x^*)$ is much less than $x^*$, i.e., $b^*(x^*) \ll x^*$, and the jet spread angle (defined in \eqref{eq:4.2}) is small. The classical (isobaric) boundary-layer approximation, first formalized by Prandtl (1925), is thereby applied, under which most streamwise gradients of the flow variables are considered small. Consequently, the radial (transverse) momentum equation reduces to $\partial P^*/\partial r^* \approx 0$, i.e., the flow is assumed isobaric throughout the entire domain \citep{PRTL1925, PRTL1942, POP2000}. As already stated, the flow is not isobaric and there is a distinct pressure deficit inside the jet (see \S~2.1).

Our assertion is that the TRJ cannot be treated as an asymptotically ``thin'' shear layer in the classical sense. This fundamental departure dictates that previously neglected streamwise and radial gradients and transport terms must be retained in the momentum equations (and in the kinetic and total energy equations).

For a statistically steady, incompressible, high-Reynolds-number free TRJ, viscous effects are negligible, and the mean mass and momentum balance equations are \citep{POP2000}:
\begin{align}
  \frac{\partial U^*}{\partial x^*} + \frac{1}{r^*}\frac{\partial (r^*V^*)}{\partial r^*} &= 0, \label{tpj1.1}\\
  \frac{\partial (U^{*2}+\overline{u'^{*2}}+P^*)}{\partial x^*} +
  \frac{1}{r^*}\frac{\partial (r^*U^*V^*+r^*\overline{u'^* v'^*})}{\partial r^*} &= 0, \label{tpj1.2}\\
  \frac{\partial (U^*V^*+\overline{u'^*v'^*})}{\partial x^*} +
  \frac{1}{r^*}\frac{\partial (r^*V^{*2}+r^*\overline{v'^{*2}})}{\partial r^*} + \frac{\partial P^*}{\partial r^*} &= \frac{\overline{w'^{*2}}}{r^*}, \label{tpj1.3}
\end{align}
with boundary conditions,
\begin{align}
  \text{$r^*=0$:}      &\qquad V^*=0, \qquad \frac{\partial U^*}{\partial r^*}=0, &\quad -\overline{u'^*v'^*}=0, \nonumber \\
  \text{$r^*=\infty$:} &\qquad U^*=0, \qquad P^*=P^*_\infty,      &\quad -\overline{u'^*v'^*}=0, \label{tpj2}
\end{align}
where $\overline{u'^{*2}}$, $\overline{v'^{*2}}$, and $\overline{w'^{*2}}$ are the variances of the turbulent velocity fluctuation components.

The pressure deficit inside the jet can be evaluated from the radial momentum equation~(\ref{tpj1.3}), which (with $\rho$ absorbed/set to unity) and rearranged, yields
\begin{equation}
  \frac{\partial P^*}{\partial r^*} =
  -\frac{\partial \left(V^{*2} + \overline{v'^{*2}}\right)}{\partial r^*}
  -\frac{V^{*2}}{r^*}
  -\frac{\overline{v'^{*2}} - \overline{w'^{*2}}}{r^*}
  -\frac{\partial \left(U^* V^* + \overline{u'^* v'^*}\right)}{\partial x^*}. \label{tpj1.4}
\end{equation}

Across the intermediate-asymptotic regime ($60 \lesssim x \lesssim 200$), the curvature term $-V^{*2}/r^*$, the cross-stream normal-stress anisotropy $-\frac{\overline{v'^{*2}} - \overline{w'^{*2}}}{r^*}$, and the streamwise transport gradient $-\frac{\partial\left(U^* V^* + \overline{u'^* v'^*}\right)}{\partial x^*}$ are small relative to the radial normal-stress gradient (see the order-of-magnitude analysis in Appendix~B). Retaining the leading radial normal-stress gradient gives
\begin{equation}
  \frac{\partial P^*}{\partial r^*}
  \approx -\frac{\partial \left(V^{*2} + \overline{v'^{*2}}\right)}{\partial r^*}. \label{tpj5}
\end{equation}
Integrating from $r^*$ to $\infty$ (where $P^* = P^*_\infty$) yields the pressure deficit:
\begin{equation}
  -\Delta P^*(x^*,r^*) = P^*_\infty - P^*(x^*,r^*)
  \approx V^{*2} + \overline{v'^{*2}}
  \approx \gamma_{\Delta p}\,\overline{v'^{*2}} > 0. \label{tpj6}
\end{equation}

In the intermediate range of $x^*/D^*$, radial mean-flow inertia satisfies $V^{*2} \ll \overline{v'^{*2}}$, consistent with the radial inertia ratio $|D|/|A|$ analyzed in Appendix~B, which remains small across the intermediate regime before growing downstream and breaking boundary-layer validity near $x_{\mathrm{max}} \sim 200$; this allows leading-order cross-stream anisotropy and residual inertia effects to be represented through $\gamma_{\Delta p} \sim \mathcal{O}(1)$. Clearly, a radial pressure gradient must exist, driven by the radial turbulence component (as observed in \citet{QN06}; see also the plane-jet analysis in \citet{MH24}, hereafter MH24), meaning that the pressure inside the jet is lower than in the ambient surroundings.

Note that, surprisingly, the streamwise momentum equation must also be modified. While the streamwise gradients $\partial P^*/\partial x^*$ and $\partial \overline{u'^{*2}}/\partial x^*$ are assumed small in classical theory, in our non-isobaric framework these gradients as well as the streamwise derivative of the area integral of the pressure, are non-negligible and must be retained in~(\ref{tpj1.2}). Together, (\ref{tpj1.2}) and~(\ref{tpj5}) (or~(\ref{tpj6})) form the governing momentum-balance equations for the present non-isobaric TRJ theory.

\subsection{The non-zero pressure deficit}
\begin{figure}
    \centering
    \centerline{\includegraphics[width=0.75\textwidth]{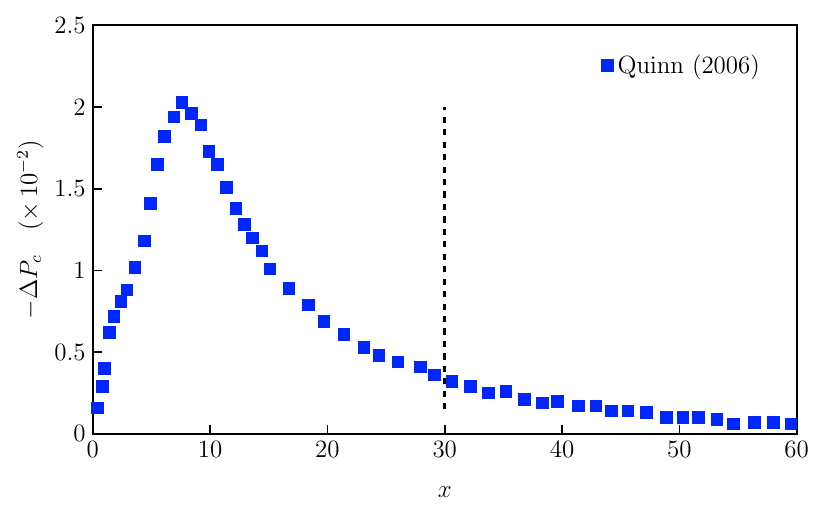}}
\caption{Spatial evolution of the centerline mean static pressure deficit normalized by the inlet dynamic pressure, $-\Delta P_c = -\rho\Delta P^*_c / \left(\frac{1}{2}\rho U^{*2}_0\right)$, versus scaled streamwise coordinate $x = x^*/D^*$ in a turbulent round jet from \citet{QN06} (laminar inlet). The dashed line at $x = 30$ marks the reference station $x_s$ used in \S\,2.2.}
    \label{fig:3}
\end{figure}

The centerline mean static pressure deficit, normalized by the inlet dynamic pressure as $-\Delta P_c = -\rho\Delta P^*_c / \left(\frac{1}{2}\rho U_0^{*2}\right)$ versus $x=x^*/D^*$, has been reported by \citet{QN06} (cited herein as QN06) for a laminar inlet flow; see figure~\ref{fig:3}. Empirical data for $-\Delta P_c$ show a rapid rise with $x$ from the inlet, peaking near the end of the potential core at $x\approx 8$. This sharp initial increase is driven by the acceleration of the core flow bounded by the annular shear layer, rapid vortex-ring roll-up, and the subsequent formation of satellite vortex rings via reconnection \citep{FH1986}. Beyond this peak region, the deficit decays as turbulent mixing expands the shear layer.

\subsection{The downstream growth of momentum flux}
Integrating the streamwise momentum equation~(\ref{tpj1.2}) radially across the jet at any $x^*$ and dividing by the inlet momentum flux $J^*_{T0}$ yields:
\begin{align}
   J_T &= 1 + \frac{2\pi}{J^*_{T0}} \int_0^\infty (-\Delta P^*(x^*,r^*)) r^*\,\mathrm{d}r^* > 1. \label{tpj6.2}
\end{align}

Let $x_s^*$ denote the nominal onset of the developed jet, conventionally cited as $x_s=x_s^*/D^* \approx 20\text{--}30$ \citep{BAL2012}. For definiteness in our scaling integrals, we adopt the reference location $x_s = 30$, indicated in figure~\ref{fig:3} by the vertical dashed line, marking the boundary beyond which the initial centerline pressure deficit peak has fully relaxed into its monotonic decay regime. Noting that the integrand in~(\ref{tpj6.2}) is strictly positive ($-\Delta P^* > 0$), it follows that the pressure deficit acts as a continuous source of streamwise momentum flux, forcing $J_T>1$ everywhere downstream of the inlet. Recognise that the change in momentum flux is due not only to the pressure change but also to the increase in jet cross-sectional area in $x^*$.

The condition $J_T>1$ is a key prediction of our theory---it is a necessary constraint that any physically sound round jet theory and experimental and numerical dataset must satisfy.

Inspection of \citet{WF69} (cited herein as WF69) and QN06 indicates that $J_u\approx 0.1J_T$; i.e., $J_u$ is about 10\% of $J_T$ in the far field. Hence, we estimate that:
\begin{equation}
J_U(x) \approx 0.9 J_T(x) \quad \text{for}\quad x \ge x_s.
\end{equation}
$J_U(x)$ is often more useful than $J_T(x)$ because it is more readily measurable. Because the pressure deficit drives a continuous growth of momentum flux, this proportional relationship dictates that $J_U(x)$ must grow downstream alongside $J_T(x)$.

Despite the extensive literature on turbulent round jets, direct experimental measurements of the total streamwise momentum flux $J_T(x)$ remain virtually non-existent. (The lone estimate for $J_U$ evaluated from the data in figure~\ref{fig:9} of \citet{PL93} is not reliable; see Appendix~D.)

\section{Lie symmetry analysis and partially self-preserving scaling laws}\label{Sec-jsl}

\subsection{Lie symmetry analysis of the governing equations}\label{Sec-jsl1}
Lie symmetry analysis (LSA) addresses the invariances of functions and differential equations (DEs) ---often describing physical systems---that are analyzed and interpreted using groups of transformations (translations, rotations, etc.). The general methods involved in LSA are detailed in \citet{CAN2002, BLU2002, ARR2015,KLI2020}, and a summary can be found in MH24.

We assume that all jet flow statistics are smooth (continuous and differentiable), which allows us to apply LSA to the whole domain. We apply LSA to the governing partial differential equations (PDEs) and the associated boundary conditions. There are two independent variables, $x^*$ and $r^*$, and several dependent variables, $\mathbf{q}^* = (U^*, V^*, P^*, \overline{u'^{*2}}, \overline{v'^{*2}}, R^*)$, where $R^*=-\overline{u'^*v'^*}$ is the (kinematic) Reynolds shear stress. The characteristic transverse length scale is the jet half-width $b^*(x^*)$ (as defined previously). Note that because $\Delta P^*=P^*-P^*_\infty$, and $P^*_\infty$ is a constant, $\Delta P^*$ must scale exactly as $P^*$.

The system of balance equations in our TRJ theory is:
\begin{eqnarray}
  \frac{\partial U^*}{\partial x^*} + \frac{1}{r^*}\frac{\partial (r^*V^*)}{\partial r^*} &=& 0 \label{tp3.1}\\ 
  \frac{\partial (U^{*2}+\overline{u'^{*2}}+P^*)}{\partial x^*} + 
            \frac{1}{r^*}\frac{\partial (r^*U^*V^* - r^*R^*)}{\partial r^*} &=& 0 \label{tp3.2} \\         
  -\Delta P^* &\approx& \gamma_{\Delta p}\overline{v'^{*2}} \label{tp3.3} \\
        R^*  &=&  C^2 U^*_c b^* \frac{\mathrm{d}b^*}{\mathrm{d}x^*} \frac{{\partial} U^*}{{\partial} r^*}  \label{tp3.R}
\end{eqnarray}
with boundary conditions,
\begin{eqnarray}
  \text{at } r^*=0:      &&\quad V^*=0, \qquad \frac{{\partial} U^*}{{\partial} r^*}=0, \quad R^*=0 \nonumber \\
  \text{at } r^*=\infty: &&\quad U^*=0, \qquad \Delta P^*=0, \quad R^*=0   \label{tp3.5}
\end{eqnarray}
An eddy-viscosity model has been invoked in equation (\ref{tp3.R}), viz $R^*=\nu^*_t \frac{\partial U^*}{\partial r^*}$, where the eddy viscosity is $\nu^*_t = C^2U^*_c b^*\frac{\mathrm{d}b^*}{\mathrm{d}x^*}$. 
Note that $\nu^*_t$ includes a dependence on the radial length scale, the jet half-width  $b^*$, which has already been defined implicitly as $U^*(x^*,b^*)=U^*_c(x^*,0)/2$.

The system of equations  (\ref{tp3.1})---(\ref{tp3.5}) is unclosed. To obtain LSA solutions we would need a model for one of the dependent variables. 

An alternative approach, which we adopt here, is to extract scaling laws from the unclosed {system} (\ref{tp3.1})--(\ref{tp3.5}). This yields equivalence relations that map one unclosed system of equations to another, producing families of solutions dependent on Lie symmetry scaling exponents (see below). These families {encompass both} physical and unphysical solutions; we identify the physical solutions by evaluating the scaling exponent from experimental data or numerical simulation.

Recognizing that the momentum flux is not invariant (established in \S~2.2), our theory requires an evolution model for $J_U$. A priori, a variety of functional forms could be considered. Because the integral pressure source term in equation~(\ref{tpj6.2}) acts continuously over extended downstream domains, physical reasoning suggests a mild, monotonic algebraic growth characterized by a constant power-law exponent $n_q$, where $0 < n_q \ll 1$. As a function of the scaled streamwise coordinate $x$ (formally defined in equation~(\ref{jsl17b})), we pose:
\begin{equation}
    J_U(x) = J_U^{xs} + C_U (x^{n_q}-x_s^{n_q}), \qquad x\ge x_s   \label{jsl5b}
\end{equation}
where $J_U^{xs}=J_U(x_s)$, and $C_U$ is an empirical growth prefactor.

This restriction can be relaxed without altering the foundational scaling framework by admitting a slowly varying exponent $n_q(x)$ that asymptotes to a limiting constant $n_{q0}$ as $x \to \infty$. If $n_{q0} > 0$, $J_U$ grows continuously downstream---matching the growth in equation~(\ref{tpj6.2}). In contrast, $n_{q0} \le 0$ corresponds to asymptotically saturated or decaying momentum flux, which is physically precluded in a free jet.

Let $\Psi$ designate the system of jet PDEs, boundary conditions, and the model for $J_U$, given by equations~(\ref{tp3.1})--(\ref{jsl5b}). Existing literature suggests that the most appropriate symmetries applicable to turbulent jets are translation in the streamwise coordinate $x^*$, and dilatations in all variables \citep{CAN2002,CHE2018,LAY2018}. The general infinitesimal forms of the global symmetry group of transformations \citep{CAN2002,BLU2002}, consisting of one translation ($-a_0$) in $x^*$ and dilatations ($a_1, a_2, \dots$) in all variables, are:
\begin{align}
  \xi_x &= a_0 + a_1 x^*, & \xi_r &= a_2 r^*, & \eta_U &= a_U U^*, & \eta_V &= a_V V^*, \nonumber \\
  \eta_P &= a_P P^*, & \eta_R &= a_R R^*, & \eta_{{u^2}} &= a_{u^2}\overline{u'^{*2}}, & \eta_b &= a_b b^*,
   \label{jsl3}
\end{align}
where $a_0\in \mathbb{R}$ is a translation parameter, and $a_1,a_2,a_U,a_V,\dots\in \mathbb{R}$ are dilatational group parameters. (By tensorial symmetry of the normal stresses, $\overline{v'^{*2}}$ shares the scaling group of $\overline{u'^{*2}}$, so $a_{v^2} = a_{u^2}$, allowing the system to be closed seamlessly).

The system $\Psi$ is invariant under the one translation ($-a_0$) and two dilatational ($a_1,a_2$) symmetry groups of transformations $G_{a_0}$, $G_{a_1}$, and $G_{a_2}$---which we combine as $G_{a_0}\circ G_{a_1}\circ G_{a_2}$ to yield the finite multi-parametric group representation:
\begin{align}
   \tilde{x}^* &= e^{a_1}\left(x^* - \frac{a_0}{a_1}\right) + \frac{a_0}{a_1}, & \tilde{r}^* &= e^{a_2}r^*, & \tilde{U}^* &= e^{a_U}U^*, & \tilde{V}^* &= e^{a_V}V^*, \nonumber \\ 
   \tilde{R}^* &= e^{a_R}R^*, & \tilde{P}^* &= e^{a_P}P^*, & \widetilde{\overline{u'^{*2}}} &= e^{a_{u^2}}\overline{u'^{*2}}, & \tilde{b}^* &= e^{a_b}b^*. \label{jsl4a}
\end{align}

We define the virtual origin and the jet half-width scaling exponent as:
\begin{align}
   x^*_0 &= \frac{a_0}{a_1}, \label{jsl6a} \\
   n_a   &= \frac{a_2}{a_1}, \label{jsl6b}
\end{align}
where we consider dilatations in $x^*$ such that $a_1 \neq 0$, and $n_q$ is the scaling exponent governing the downstream evolution of the momentum flux introduced in \eqref{jsl5b}.

The virtual origin, $x^*_0$, defined by the flow spreading, does not strictly coincide with the jet inlet, which is at the coordinate origin. However, these two points are very close---hence their difference is negligible further downstream.

We simplify the ensuing calculations by anticipating the scaling for $b^*\sim x^{*n_b}$ (where $n_b=a_b/a_1$) and setting $n_b=n_a$. Inserting (\ref{jsl4a}) into the balance equations~(\ref{tp3.1})--(\ref{tp3.R}) and demanding them to be invariant under this group of transformations leads to the following expressions for the scaling exponents (with $n_b=n_a$):
\begin{align}
   n_U - 1  &= n_V - n_a,  \label{jsl7.1} \\
  2n_U - 1  &= n_{u^2}-1 = n_P-1 = n_U+n_V-n_a = n_R - n_a. \label{jsl7.2}
\end{align}

The transformations must also be consistent with the model for $J_U$. Furthermore, the transformations for the Reynolds shear stress $R^* = \nu^*_t \frac{\partial U^*}{\partial r^*}$ must be consistent with its constituent variables. These give the further restrictions:
\begin{align}
    2n_U   + 2n_a &= n_q, \label{jsl7.3} \\
    n_{u^2}+ 2n_a &= n_q. \label{jsl7.4}
\end{align}

Solving these yields the following expressions for the transformation group scaling exponents:
\begin{align}
   n_U &= \frac{a_U}{a_1} = -n_a + \frac{n_q}{2}, \\
   n_V &= \frac{a_V}{a_1} = -1 + \frac{n_q}{2}, \\
   n_R &= \frac{a_R}{a_1} = -1 - n_a + n_q,    \label{jsl8} \\
   n_{u^2} &= \frac{a_{u^2}}{a_1} = -2n_a + n_q, \\
   n_P &= \frac{a_P}{a_1} = n_{u^2} = -2n_a + n_q, \\
   n_{\Delta P} &= \frac{a_{\Delta P}}{a_1} = n_P = -2n_a + n_q.  \label{jsl10}
\end{align}

If the full radial momentum equation~(\ref{tpj1.3}), with all its terms retained, had been considered, then global (complete) self-preservation would demand $n_a = 1$ and $n_q = 0$; we may refer to this canonical state as the ideal case. While this ideal limit is difficult to realize in laboratory facilities where ambient confinement and weak turbulent recirculation occur, DNS comes closer to $n_a = 1$ when its finite domain uses non-confining outer boundary conditions without facility backflow, helping explain near-$n_a = 1$ trends reported in DNS \citep{BOR1998,BOG2009,NGU2024}. In contrast, laboratory turbulent round jets overwhelmingly exhibit superlinear growth, i.e., $n_a > 1$ and $n_q > 0$ (as we will show in \S~4); thus, global self-preservation is broken in physical TRJs. The system must instead evolve in regimes characterized by PSP (at lower order moments only; see \S~1). As we shall demonstrate, our current theoretical framework naturally encompasses this broader landscape, admitting PSP solutions across the full parameter space where $n_a > 1$ and $n_q > 0$.

The characteristic equations are therefore given by:
\begin{align}
  \frac{\mathrm{d}x^*}{x^*-x^*_0} &= \frac{\mathrm{d}r^*}{n_a r^*} 
  = \frac{\mathrm{d}U^*}{-\left(n_a-\frac{1}{2}n_q\right)U^*}
  = \frac{\mathrm{d}V^*}{-\left(1-\frac{1}{2}n_q\right)V^*} \notag \\
  &= \frac{\mathrm{d}P^*}{-(2n_a-n_q)P^*}
  = \frac{\mathrm{d}\overline{u'^{*2}}}{-(2n_a-n_q)\overline{u'^{*2}}} 
  = \frac{\mathrm{d}R^*}{-(1+n_a-n_q)R^*}.
\label{jsl16}
\end{align}
Clearly, for a non-zero translation we have $a_0\neq 0$, and for non-zero dilatations $a_1\neq 0$ and $a_2\neq 0$.

The first two ratios in \eqref{jsl16} give the scaled coordinate:
\begin{equation}
  \hat{r} = \frac{r^*}{D^*}\left(\frac{x^*-x^*_0}{D^*}\right)^{-n_a} 
          = \frac{r^*}{D^*}x^{-n_a}, \label{jsl17}
\end{equation}
where
\begin{equation}
  x = \frac{x^*-x^*_0}{D^*} \label{jsl17b}
\end{equation}
is the new scaled streamwise coordinate, and $D^*$ is a characteristic length scale such as the jet inlet diameter. The dimensionless jet half-width ($b = b^*/D^*$) is defined by:
\begin{equation}
    b = b_u\left(\frac{x^*-x^*_0}{D^*}\right)^{n_a} = b_u x^{n_a}, \label{jsl18}
\end{equation} 
where $b_u$ is a constant that depends on initial and boundary conditions. A more conventional radial similarity coordinate is defined by: 
\begin{equation}
  r = \frac{\hat{r}}{b_u} = \frac{r^*}{b^*}. \label{jsl19}
\end{equation}    
All dimensionless flow variables are expressed in terms of the coordinates $x$ and $r$.

The dimensionless jet spreading rate is:
\begin{equation}
  \alpha = \frac{\mathrm{d}b}{\mathrm{d}x} = n_a b_u x^{n_a-1}, \label{jsl20}
\end{equation}    
where the spreading rate $\alpha(x)$ evolves with the half-width coefficient $b_u$.

Solving the characteristic equations~\eqref{jsl16} yields the scaling laws for the remaining flow quantities as functions of the similarity coordinates $x$ and $r$.

Physically, $n_a$ governs the far-field growth of the jet half-width, while $n_q$ governs the downstream evolution of the jet momentum flux. Classical turbulent jet theory corresponds to linear spreading with $n_a=1$ and $n_q=0$, yielding a constant spreading rate, $\alpha=b_u$, and exact conservation of momentum flux.

For transforming partial derivatives under the coordinate transformation, we apply the chain rule. Assuming a separable leading-order asymptotic function (e.g., long-streamwise asymptotic scaling), $z(x,r)=g(x)f(r)$, we obtain:
\begin{align}
   \frac{\partial z}{\partial x^*} &= \frac{1}{D^*}\frac{\mathrm{d}g}{\mathrm{d}x}f - \frac{n_a}{D^*}x^{-1}gr\frac{\mathrm{d}f}{\mathrm{d}r},  \label{jsl22}\\
   \frac{\partial z}{\partial r^*} &= \frac{g}{b^*}\frac{\mathrm{d}f}{\mathrm{d}r}.  \label{jsl23}
\end{align}
In particular, if $g(x)=1$, then $\frac{\partial f}{\partial x^*} = - \frac{n_a}{D^*}\frac{r}{x}\frac{\mathrm{d}f}{\mathrm{d}r}$, and $\frac{\partial f}{\partial r^*} = \frac{1}{b^*}\frac{\mathrm{d}f}{\mathrm{d}r}$.


\subsection{The partially self-preserving scaling laws}
Invoking separation of variables, the partially self-preserving solutions of flow variables in the far field take the form $F(x,r)=F_c(x)f(r)$, where $F_c(x)$ denotes the characteristic streamwise scaling function of the jet variable and $f(r)$ is the normalized radial profile, which is a function of $r$ only. The function $f(r)$ emerges from the integration of the reduced system of first-order differential equations~(\ref{jsl16}) with respect to $x$, thus yielding ``constants'' of integration that are functions of $r$.

Solving \eqref{jsl16} under these assumptions yields the following leading-order scaling laws for the primary jet measures (normalizing by the inlet centerline velocity $U^*_0$):
\begin{align}
  U &= \frac{U^*}{U^*_0} \approx x^{-n_a+\frac{n_q}{2}}f_U(r), \label{jslla} \\
  V &= \frac{V^*}{U^*_0} \approx x^{-1+\frac{n_q}{2}}f_V(r), \label{jsllb} \\
  R &= \frac{-\overline{u'^*v'^*}}{U^{*2}_0} \approx x^{-1-n_a+n_q}f_R(r), \label{jsllc} \\
  \overline{u'^2} &= \frac{\overline{u'^{*2}}}{U^{*2}_0} \approx x^{-2n_a+n_q}f^2_u(r), \label{jslld} \\
  P &= \frac{P^*}{U^{*2}_0} \approx x^{-2n_a+n_q}f_{P}(r). \label{jsllg}
\end{align}
Here, the profile of the root-mean-square (r.m.s.) velocity fluctuation is defined relative to the local centerline velocity scale as $f_u(r) = u'_{\mathrm{rms}}/U_c$ (where $u'_{\mathrm{rms}} = \sqrt{\overline{u'^2}}$ and $U_c$ is the scaled centerline mean velocity). For the turbulent kinetic energy $k = \tfrac{1}{2}(\overline{u'^2} + \overline{v'^2} + \overline{w'^2})$ to follow a single power-law scaling in $x$ within the similarity regime, all three diagonal Reynolds-stress components are taken to share the same downstream exponent ($-2n_a + n_q$). Accordingly, $\overline{v'^2}$ and $\overline{w'^2}$ scale with $x^{-2n_a+n_q}$ alongside $\overline{u'^2}$ (while allowing distinct radial profiles and anisotropy levels), yielding
\begin{equation}
  \overline{v'^2} \approx x^{-2n_a+n_q}f^2_v(r), \qquad 
  \overline{w'^2} \approx x^{-2n_a+n_q}f^2_w(r), \label{jsll_vw}
\end{equation}
with $f_v(r) = v'_{\mathrm{rms}}/U_c$ and $f_w(r) = w'_{\mathrm{rms}}/U_c$. Note that $f_{\Delta P} = -f_P$.

In dimensionless variables, the balance equations remain form-invariant:
\begin{align}
  \frac{\partial U}{\partial x} + \frac{1}{r}\frac{\partial (rV)}{\partial r} &= 0, \label{zp3.1}\\ 
  \frac{\partial (U^{2}+\overline{u'^2}+P)}{\partial x} + 
            \frac{1}{r}\frac{\partial (rUV - rR)}{\partial r} &= 0, \label{zp3.2} \\         
     -\Delta P &\approx V^2+\overline{v'^2}, \label{zp3.3} \\
        R  &= \nu_t \frac{\partial U}{\partial r} = C^2 U_c b \frac{\mathrm{d}b}{\mathrm{d}x} \frac{\partial U}{\partial r}, \label{zp3.4}
\end{align}
subject to the boundary conditions
\begin{align}
  \text{at } r=0:      \quad & V=0, \qquad \frac{\partial U}{\partial r}=0, \qquad R=0, \notag \\
  \text{at } r=\infty: \quad & U=0, \qquad \Delta P=0, \qquad\quad R=0, \label{zp3.5}
\end{align}
where the eddy-viscosity formulation \eqref{zp3.4} is detailed in \S~4.4.

The predicted scaling laws are non-universal; the exponents $n_a$ and $n_q$ presumably depend upon specific flow and facility conditions (evaluated empirically in \S~4.2).

It was long assumed that the jet behaviour in the far field is independent of initial conditions. However, since the late 1980s, analytical studies have suggested that such a universal state is unlikely; rather, there could exist a multiplicity of partially self-preserving states, each determined by its initial conditions whose influence never disappears \citep{WYG1986, GEO1989,GEO2012,GEO2004,HIC2013}. This sensitivity finds a natural mathematical framework in our Lie group approach, which directly embeds the physical conditions into the formulation as scaling exponents.

We note that our analysis can be extended to the TKE equation and its associated variables (transport, production, diffusion, and dissipation). However, validating these predictions rigorously is not possible due to a lack of spatially resolved data. We nevertheless summarize these theoretical predictions in Appendix~A for completeness.



\subsection{Asymptotic scaling of the momentum flux}
We obtain the evolution of $J_T(x)$ by integrating equation~\eqref{tpj6.2}. Substituting the scaling law for the pressure deficit, equation~\eqref{jsllg}, with the coordinate transformation $r^* = b^* r = b_u D^* x^{n_a} r$, and using equations~\eqref{jsl22} and \eqref{jsl23}, we find that:
\begin{equation}
  J_T(x) = J_T^{xs} + 
  \left(\frac{2\pi D^{*2} b_u^2 U_0^{*2}}{J^*_{T0}}\int_0^\infty 
       - f_{\Delta P}(r) r\,\mathrm{d}r\right) \left[x^{n_q}\right]_{x_s}^x.
\label{jsl32}
\end{equation}
The term inside the parentheses is a definite integral over $r$. It converges under the mild condition that $-f_{\Delta P}(r)$ approaches zero faster than $1/r^2$ as $r\to \infty$; experimental measurements confirm that $-f_{\Delta P}$ decays well within this bound \citep{WF69,QN06}. The integral thus evaluates to a finite constant. Absorbing $2\pi$ and all remaining prefactors into an empirical constant $C_T$, we obtain:
\begin{equation}
  J_T(x) = J_T^{xs} + C_T (x^{n_q}-x_s^{n_q}), \qquad x\ge x_s. \label{jsl33b}
\end{equation} 

This confirms that $J_T(x)$ scales with $x$ in the same way as our model for $J_U(x)$ in equation~\eqref{jsl5b}. (As a consistency check, directly integrating the mean velocity using \eqref{jslla} and $2\pi r^*\,\mathrm{d}r^* = 2\pi b^{*2} r\,\mathrm{d}r \sim x^{2n_a}$ yields $J_U \sim x^{-2n_a+n_q} \cdot x^{2n_a} = x^{n_q}$, with all prefactors absorbed into $C_U$, validating the internal consistency of the derived symmetry group.)


\section{Results and validation}\label{Sec-Results}
All flow variables are non-dimensionalized by the inlet centerline velocity $U^*_0$ and characteristic jet length scales: the dimensionless streamwise distance is $x \equiv (x^*-x^*_0)/D^*$, and transverse coordinates are scaled by the local jet half-width $b^*(x^*)$ such that $r = r^*/b^*$. In experimental investigations, data are typically presented against the physical downstream distance $x^*/D^*$. Because the virtual origin is small ($|x_0^*/D^*| \ll x^*/D^*$), $x$ is asymptotically close to $x^*/D^*$ in the far field ($x \approx x^*/D^*$).

The dimensionless mean centerline velocity is $U_c(x) \equiv U^*(x^*, 0)/U^*_0$. We designate the dimensionless root-mean-square (r.m.s.) turbulent velocity fluctuations as $u_{\mathrm{rms}}(x,r) = \sqrt{\overline{u^{\prime*2}}}/U^*_0$ and $v_{\mathrm{rms}}(x,r) = \sqrt{\overline{v^{\prime*2}}}/U^*_0$. Their corresponding centerline ($r=0$) values are denoted by $u_{\mathrm{rms},c}(x) = u_{\mathrm{rms}}(x,0)$ and $v_{\mathrm{rms},c}(x) = v_{\mathrm{rms}}(x,0)$, while the local turbulence intensity ratio is given $u_{\mathrm{rms},c}(x)/U_c(x)$.

\subsection{Review of data}\label{subsec:data_review}
We first examine the downstream variations of the flow variables. Despite the vast literature on turbulent round jets, surprisingly few investigations have reported the downstream evolution of the total momentum flux $J_{T}$. Experimental campaigns have historically focused on flow dynamics, such as shear-layer instability, vortex pairing, coherent structures, entrainment, and turbulent energy budgets \citep[see][]{BAL2012} --- much less effort has been paid to the asymptotic statistics of jets necessary to explore self-preservation. To accurately determine both scaling exponents $n_a$ and $n_q$, far-field data for at least two linearly independent scaling measures are required (e.g. $b$ and $U_c$, or $U_c$ and $J_U$).

Unfortunately, experimental datasets of sufficient streamwise extent and spatial resolution to evaluate both scaling exponents simultaneously remain scarce. \citet{WF69} reported measurements of  $U_{c}(x)$, alongside the turbulence intensity ratios $u_{\mathrm{rms},c}(x)/U_{c}(x)$ and $v_{\mathrm{rms},c}(x)/U_{c}(x)$. \citet{QN06} measured $U_{c}(x)$, $u_{\mathrm{rms},c}(x)$, and $v_{\mathrm{rms},c}(x)$. \citet{HH1982} (cited herein as HH82) reported measurements of $U_{c}(x)$ and $u_{\mathrm{rms},c}(x)$, but not $v_{\mathrm{rms},c}(x)$. Similarly, \citet{HH1989} (cited herein as HH89) investigated excited and unexcited elliptic jets, reporting $U_{c}(x)$ and $u_{\mathrm{rms},c}(x)$, but not $v_{\mathrm{rms},c}(x)$. Finally, \citet{HUS1994} focused predominantly on the radial profiles of jet variables rather than extended streamwise decays.

In \citet{LAI2019}, the measurement domain was short, spanning only $x^*/D^* \le 37$. Other experimental campaigns investigated specific facility configurations. The near-to-intermediate field dynamics were investigated by \citet{FEL2009a,FEL2009b}. Variations in nozzle geometry, contraction ratios, and boundary layer states have been studied comprehensively across both structural features \citep{ANT1980,ANT2001,ROM2001,XU2002,BUR2004a,BUR2004b} and downstream mixing efficiencies \citep{UDD2007,MAL1997,MI2001,NAT2006}.

A notable exception is \citet{ZH1982} (cited herein as ZH82), who provided extensive measurements across mixing layers, plane jets, and round jets. His primary objective was to investigate the lasting effect of initial and boundary conditions on these free shear flows. He documented longitudinal measurements of mean and turbulent quantities, as well as the downstream evolution of integral widths, extending up to 200 diameters downstream ($x^*/D^* \le 200$).

\begin{figure}
  \centering
  \begin{subfigure}[b]{0.50\textwidth}
    \centering
    \includegraphics[height=7.2cm]{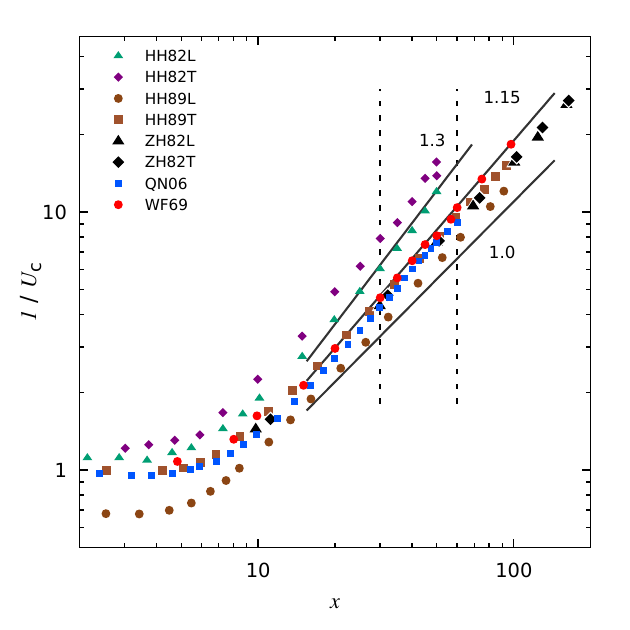}
    \vspace{-2.0em}
    \caption{}
    \label{fig:4a}
  \end{subfigure}

  \hspace{-0.5cm}
  \begin{subfigure}[b]{0.5\textwidth}
    \centering
    \includegraphics[height=7.5cm]{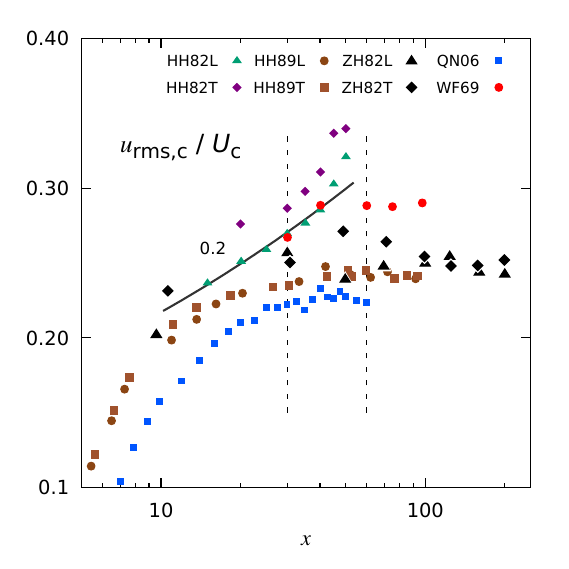}
    \vspace{-2.0em}
    \caption{}
    \label{fig:4b}
  \end{subfigure}
  \hspace{0.0cm}
  \begin{subfigure}[b]{0.5\textwidth}
    \centering
    \includegraphics[height=7.0cm]{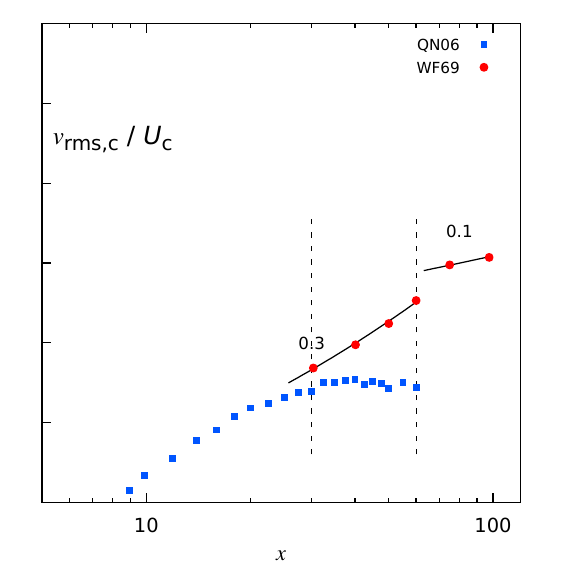}
    \vspace{-0.4cm}
    \caption{}
    \label{fig:4c}
  \end{subfigure}
\caption{Log--log downstream variations of normalized centerline mean and turbulent velocity scales against the scaled streamwise coordinate $x$: 
($a$) inverse mean centerline velocity $1/U_c$ across experimental data from \citet{WF69}, \citet{QN06}, \citet{HH1982}, \citet{HH1989}, and \citet{ZH1982} for laminar (L) and turbulent (T) inlet boundary layer states, with solid lines denoting the power-law scaling ($\sim x^{n_a - n_q/2}$) from equation~\eqref{eq:4.1} for reference slopes of $1.0$, $1.15$, and $1.30$; ($b$) streamwise turbulence intensity ratio $u_{\mathrm{rms},c}/U_c$ across the same five investigations, with an empirical reference slope of $0.2$; and ($c$) transverse turbulence intensity ratio $v_{\mathrm{rms},c}/U_c$ from \citet{WF69} and \citet{QN06}, with reference slopes of $0.3$ and $0.1$. 
In all panels, vertical dashed lines at $x = 30$ and $60$ mark the nominal onset location $x_s$ and the onset of the partially self-preserving regime $x_{\mathrm{psp}}$, respectively.}
  \label{fig:4}
\end{figure}

\subsection{Evaluation of $n_a$ and $n_q$ --- superlinear spread}
To calibrate and bound the primary scaling exponents $n_a$ and $n_q$, we combine physical reasoning with the limited far-field experimental data available. Given the lack of direct mass-flux measurements ($Q$), we first establish a plausible range for $n_q$ based on physical constraints, enabling us to evaluate $n_a$ by fitting the available dataset.
 
Figure~\ref{fig:4} shows the streamwise variations of centerline metrics. Figure~\ref{fig:4a} shows the inverse centerline mean velocity, $1/U_c(x)$, for a wide range of initial conditions from WF69, QN06, HH82, HH89, and ZH82. The two cases HH82L and HH82T correspond to pipe lengths $L^*_p = 7.62$~cm and $91.44$~cm, which yield, respectively, laminar and fully developed turbulent jet inlet flow conditions. Similarly, the cases ZH82L and ZH82T, as well as HH89L and HH89T, correspond to laminar and fully developed turbulent inflow conditions, respectively. WF69 and QN06 both feature laminar inlet flows.

Data (symbols) and empirical fits to the intermediate-to-far field are shown; lines bounding a $\pm 15\%$ variation in the slopes show that the scatter falls comfortably within this range. They establish a consistent power-law decay of the centerline velocity: WF69 and QN06 both display $1/U_c(x) \sim x^{1.15}$, whereas HH89 and ZH82 exhibit $1/U_c(x) \sim x^{1.10}$. In contrast, the HH82 dataset demonstrates a notably steeper scaling of $1/U_c(x) \sim x^{1.30}$ (as depicted in figure~\ref{fig:4a}). 

Figure~\ref{fig:4b} compares the $x$-variations of the centerline turbulence intensity ratio, $u_{\mathrm{rms},c}(x)/U_c(x)$, for the same cases. While the mature jets asymptote toward constant plateau values, the profile for HH82 fails to saturate, instead diverging continuously. This lack of saturation indicates that the HH82 flow has not achieved equilibrium within the measured domain.

Figure~\ref{fig:4c} compares the centerline transverse turbulence intensity ratio $v_{\mathrm{rms},c}(x)/U_c(x)$ (symbols) from WF69 and QN06. (HH82, HH89, and ZH82 do not provide measurements of $v_{\mathrm{rms},c}$ against $x$.)

Although the downstream variations display expected differences across facilities, clear trends also emerge. For the streamwise intensity, all datasets except HH82 converge to $u_{\mathrm{rms},c}/U_c \approx 0.26 \pm 0.03$ across the intermediate-asymptotic window $60 \lesssim x \lesssim 200$ (figure~\ref{fig:4b}). Transverse fluctuations, however, reveal a distinct development history (figure~\ref{fig:4c}). While the data of QN06 plateau early at $v_{\mathrm{rms},c}/U_c \approx 0.17$ for $x > 30$, the measurements of WF69 exhibit sustained growth, scaling as $v_{\mathrm{rms},c}/U_c \sim x^{0.3}$ across $30 < x < 60$, before relaxing toward a near-constant state ($\sim x^{0.1}$) beyond $x \approx 60$. This delayed relaxation provides clear empirical evidence for the onset of the partially self-preserving regime at $x_{\mathrm{psp}} \approx 60$. In this mature regime, the transverse intensity for WF69 settles at $v_{\mathrm{rms},c}/U_c \approx 0.22\text{--}0.25$, higher than the $0.17$ observed in QN06---a spread comparable to the inter-facility variation seen in $u_{\mathrm{rms},c}/U_c$ (figure~\ref{fig:4b}).

These empirical trends corroborate the multi-stage route to self-preservation outlined by \citet{WF69}, \citet{GEO1989}, and \citet{BAL2012}. While LSA dictates that $U_c$, $u_{\mathrm{rms},c}$, and $v_{\mathrm{rms},c}$ share the identical streamwise scaling $x^{-n_a+n_q/2}$ within a PSP regime (equations~(\ref{jslla})--(\ref{jsll_vw})), the spatial location where this balance takes hold must be determined empirically. Across the datasets examined here, mean velocity fields exhibit nominal power-law collapse relatively early ($x \approx 20\text{--}30$), whereas turbulence intensities continue adjusting through the intermediate field ($x < 60$, visible in the curvature of figures~\ref{fig:4b} and~\ref{fig:4c}) before relaxing into plateaus beyond a representative onset location $x_{\mathrm{psp}} \approx 60$ (see figure~\ref{fig:4}). Individually, the apparent onset varies across facilities---occurring around $x_{\mathrm{psp}} \approx 30$ in QN06, $\approx 40$ in HH89 and WF69, and $\approx 60$ in ZH82---so $x_{\mathrm{psp}} \approx 60$ serves as a practical working benchmark that reconciles early mean-velocity collapse with the delayed relaxation of transverse fluctuations.

Datasets from the same facility with markedly different nozzle states---specifically the laminar (L) and turbulent (T) configurations in HH89 and ZH82 (and, qualitatively, HH82)---exhibit matching intra-facility trends and converge downstream to the identical mean-decay exponent ($n_a - n_q/2 \approx 1.10$ in HH89 and ZH82) and similar $u_{\mathrm{rms},c}/U_c$ plateaus. Thus, while initial nozzle conditions strongly influence near- and intermediate-field development, once the flow enters the far field ($x \gtrsim x_{\mathrm{psp}}$) the memory of inlet conditions fades, and the observable PSP window, scaling exponents ($n_a$, $n_q$), and turbulence intensity plateaus are governed primarily by ambient facility conditions---notably domain confinement and recirculating turbulent backflow. Thus, the change of initial flow conditions, seem to play a diminished, but perhaps not entirely negligible, effect in the far field.

We adopt the empirical far-field values established for $x > 60$, where $u_{\mathrm{rms},c}/U_c \approx 0.26 \pm 0.03$ and $v_{\mathrm{rms},c}/U_c \approx 0.21 \pm 0.04$ (based on the the data of WF69, compared with the lower bound of $0.17$ from QN06).

Returning to the mean flow, our analytical model gives
\begin{equation}  
\frac{1}{U_c(x)} \approx \frac{1}{K_1} x^{n_a - n_q/2}. \label{eq:4.1}
\end{equation} 
Equating this theoretical scaling with the empirical centerline decay slopes established in figure~\ref{fig:4a}, we obtain $n_a - n_q/2 \approx 1.15$ for WF69 and QN06, while the HH89 and ZH82 datasets yield $1.10$ (for reference, classical theory such as \citet{MAL1997} assumes $n_a = 1$, $n_q = 0$, and $K_1 \approx 6$). 

We focus our scaling exponent evaluation on $n_q$. Since the internal pressure deficit drives a downstream increase in momentum flux (as established in \S~2.2), physical consistency demands that $n_q$ be strictly positive but small ($0 < n_q \ll 1$). For turbulent plane jets (TPJ) we previously found that $0.1 \le n_q \le 0.31$ (see MH24), which provides a basis for estimating a realistic range of $n_q$ in a TRJ.

Using the relations $n_a - n_q/2 \approx 1.10$ and $1.15$ extracted from the data, we perform a parametric evaluation of $n_a$ over the physical range $0 < n_q \le 0.3$, as summarized in table~\ref{tab:1}. With $n_a > 1$ (specifically $n_a \gtrsim 1.10$) in a TRJ establishing that the jet spreading $b(x) \sim x^{n_a}$ is strictly superlinear, the representative range $1.125 \lesssim n_a \lesssim 1.30$ spans from the lower-decay group (HH89, ZH82) at $n_q = 0.05$ ($n_a = 1.125$) to the higher-decay group (WF69, QN06) at $n_q = 0.30$ ($n_a = 1.300$), with $n_a = 1.125$ (at $n_q = 0.05$) -- providing a working rule for the lower bound.

\begin{table}
\renewcommand{\arraystretch}{1.25}
\centering
\begin{tabular}{ccc}
\hline
$n_q$ & $n_a$ (WF69, QN06) & $n_a$ (HH89, ZH82) \\
\hline
0.05 & 1.175 & 1.125 \\
0.10 & 1.200 & 1.150 \\
0.20 & 1.250 & 1.200 \\
0.30 & 1.300 & 1.250 \\
\hline
\end{tabular}
\caption{Parametric evaluation of the jet half-width growth exponent $n_a$ for $0 < n_q \le 0.3$, in the intermediate-asymptotic regime ($60\lesssim x\lesssim 200$), from the empirical relations $n_a - n_q/2 \approx 1.15$ (WF69, QN06) and $1.10$ (HH89, ZH82).}
\label{tab:1}
\end{table}

\subsection{Generalized scaling laws and the intermediate asymptotic regime}

\begin{figure}
\centering
\includegraphics[width=0.7\textwidth]{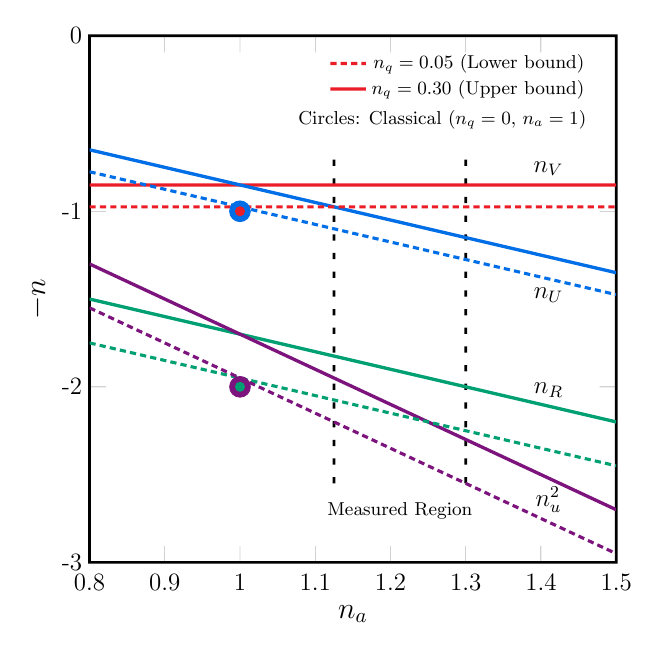}
\caption{Streamwise decay exponents, $-n$, as a function of the jet half-width growth scaling exponent $n_a$ at fixed momentum flux growth exponent values: $n_q = 0.05$ (dashed curves, lower bound) and $n_q = 0.30$ (solid curves, upper bound). Curves depict the analytical behavior derived from equations~(\ref{jslla})--(\ref{jsllg}) for the mean velocity components ($n_U$, $n_V$), the normal stress component ($n_{u^2}$), and the transverse Reynolds shear stress component ($n_R$). The classical cases ($n_q = 0$, $n_a = 1$) are indicated at their respective decay coordinates ($-n = -1$ and $-n = -2$) by color-coded concentric circles, distinguishing the degenerate metric pairs: outer blue / inner red for ($n_U$, $n_V$), and outer purple / inner green for ($n_{u^2}$, $n_R$). Vertical dashed lines bound the experimentally measured region $1.125 \le n_a \le 1.30$.}
  \label{fig:5}
\end{figure}

Figure~\ref{fig:5} depicts the streamwise scaling exponents $n$ (defined via the decay law $\sim x^{-n}$) plotted against $n_a$ for the lower and upper bounds of $n_q=0.05$ and $0.30$. The individual fields scale as follows: the mean velocities obey $U\sim x^{-n_U}$ and $V\sim x^{-n_V}$, the Reynolds shear stress scales as $R\sim x^{-n_R}$, and the r.m.s.\ of the velocity fluctuations decay as $u_{\mathrm{rms},c} \sim x^{-n_u}$. All other primary flow variables follow one of these core scaling laws. For example, $v_{\mathrm{rms},c} \sim w_{\mathrm{rms},c} \sim x^{-n_u}$, $P \sim x^{-n_P}$, where $n_P = n_{u^2}$ (with $n_{u^2}=2n_u$). Conversely, integrated bulk metrics scale with positive streamwise exponents: the mass flux grows as $Q_m\sim x^{n_Q}$ with $n_Q=n_a+n_q/2$ (following equation~\ref{I3}), the mean momentum flux scales as $J_U\sim x^{n_q}$, and the jet half-width expands as $b\sim x^{n_a}$. To illustrate, the specific scaling exponents for the lower-bound ($n_a=1.125$, $n_q=0.05$) and the upper-bound ($n_a=1.30$, $n_q=0.30$) regimes are listed in table~\ref{tab:2}. These derived scaling laws represent a substantial quantitative departure from classical predictions, modifying the scaling exponents of the mean velocity by up to $15\%$, of the jet spreading by up to $30\%$, and of the integrated mass flux by up to $45\%$.

Spanning these bounds, the jet half-width expands at rates ranging from $b(x) \sim x^{1.125}$ to $x^{1.30}$. Consequently, the local angle of spread $\theta$ is given by
\begin{equation}
      \tan \theta = \frac{\mathrm{d}b}{\mathrm{d}x} = b_u n_a x^{n_a-1} \sim 
      \left\{ \begin{array}{ll}
            x^{0.125}, & \mbox{for the lower bound } (n_a = 1.125), \\
            x^{0.30},   & \mbox{for the upper bound } (n_a = 1.30).
      \end{array} \right. \label{eq:4.2}
\end{equation}
Formally, these relations imply that $\tan \theta \to \infty$ as $x \to \infty$, driving $\theta$ toward $\pi/2$! 

This continuous increase in the angle of spread underscores a key physical insight: the non-isobaric boundary-layer approximation, which remains valid only while the divergence angle $\theta$ is small and radial mean inertia remains small, must eventually break down downstream as $\theta$ grows. Consequently, rather than extending to infinity, the derived partially self-preserving regimes act as intermediate asymptotics over a bounded streamwise window. Beyond this range, superlinear expansion invalidates the boundary-layer approximation and the flow departs from jet-like characteristics.

Figure~\ref{fig:5} demonstrates that most exponents governing the streamwise decay of the flow metrics become increasingly negative as $n_a$ increases relative to the classical case ($n_a=1$, $n_q=0$ --- concentric circles); hence, the corresponding metrics exhibit steeper downstream decay. The sole exception is the radial mean velocity exponent, $n_V = 1 - n_q/2$, which is independent of $n_a$.

\begin{table}
\renewcommand{\arraystretch}{1.4}
\centering
\begin{tabular}{lcccccccc}
\hline
Theory Case & $n_a$ & $n_q$ & $n_Q$ & $n_U$ & $n_V$ & $n_{u^2}$ & $n_P, n_{\Delta P}$ & $n_R$ \\
\hline
\noalign{\smallskip}
Classical   & 1.000 & 0.00 & 1.00 & 1.00 & 1.00  & 2.00 & ($\Delta P=0$) & 2.00 \\
Lower Bound & 1.125 & 0.05 & 1.15 & 1.10 & 0.975 & 2.20 & 2.20 & 2.075 \\
Upper Bound & 1.300 & 0.30 & 1.45 & 1.15 & 0.85  & 2.30 & 2.30 & 2.00 \\
\hline
\end{tabular}
\caption{The scaling exponents in the intermediate-asymptotic regime ($60\lesssim x\lesssim 200$) governing the spatial distribution of the flow variables ($\sim x^{-n}$) calculated from equations~(\ref{jslla})--(\ref{jsllg}). The mass flux exponent in $Q_m \sim x^{n_Q}$ denotes growth. The Lower Bound corresponds to a minimal momentum flux increase ($n_q = 0.05$), while the Upper Bound ($n_q = 0.30$) is the upper limit of the evaluated range.}

\label{tab:2}
\end{table}

\subsection{Leading-order asymptotic profiles} 
Our theory can be naturally cast as a \textit{formal asymptotic expansion} in a small, slowly varying parameter $\epsilon(x)$ that measures the local departure from self-preservation. Physically, $\epsilon(x)$ quantifies the relative importance of the streamwise gradients (Term~B in Appendix~B) compared with the radial normal-stress gradient (Term~A in Appendix~B) that sets the local radial balance. Evaluated at the shear layer scale $r \sim b(x)$, we define this ordering parameter as:
\begin{equation}
\epsilon(x)  \equiv \frac{|B|}{|A|}= \left. \frac{\left|-\frac{\partial}{\partial x}\left(UV - R\right)\right|}{\left|-\frac{\partial}{\partial r}\left(\overline{v'^{2}}\right)\right|} \right|_{r \sim b(x)}.
\label{eq:eps_def}
\end{equation}
Physically, $\epsilon(x) \ll 1$ formalizes the boundary-layer hypothesis: radial gradients dominate the local balance, while streamwise variations enter only as higher-order correction terms.

Under this ordering, the transverse profiles adjust at $\mathcal{O}(1)$ for a fixed $x$, while the centerline amplitude acts as a gradually decaying multiplicative factor. To leading order, this yields:
\begin{equation}
U_{c}(x) = U_{c0}\,x^{-\alpha}, \label{eq:4.4}
\end{equation}
where $\alpha=n_a-n_q/2$ is given by equation~(\ref{jslla}) and $U_{c0}$ is fixed from empirical data. We adopt this minimal ordering ($\epsilon \ll 1$) and retain only the leading-order amplitudes. The full matched-asymptotic expansion and its higher-order solvability conditions are deferred to a future study.

Evaluating the transverse momentum balance under the LSA-derived scaling 
laws proves that this PSP regime is not an unconstrained asymptotic state at downstream infinity, but rather an intermediate asymptotic regime confined to a finite spatial domain, bounded by two distinct theoretical limits:
\begin{equation}
\epsilon(x) \sim x^{n_a - 2} \sim x^{-0.70} \ll 1 \quad \text{for } x \ge x_{\mathrm{psp}} \approx 60,
\label{eq:eps_horizon}
\end{equation}
and
\begin{equation}
\frac{|D|}{|A|} \sim x^{2n_a - 2} \sim x^{+0.60} = \mathcal{O}(1) \quad \text{as } x \to x_{\mathrm{max}} \sim 200,
\label{eq:upper_horizon}
\end{equation}
where $A$, $B$, and $D$ denote the radial normal-stress gradient, the streamwise transport
gradient, and the radial mean-inertia gradient, respectively (see Appendix~B). The lower
bound ($x_{\mathrm{psp}} \approx 60$) marks the location where the perturbation parameter
$\epsilon(x)$ decays sufficiently for the transverse pressure-stress balance ($-\Delta P \approx \gamma_{\Delta p} \overline{v'^2}$) to become dominant, explaining why the settling of second-order stresses lags behind the leading-order mean velocity. Conversely, the upper bound ($x_{\mathrm{max}} \sim 200$, predicted in Appendix~C) is governed by the superlinear spreading ($n_a > 1$), which causes the radial mean-inertia gradient $D$ to grow relative to $A$, eventually dismantling boundary-layer approximations and forcing the breakdown of the jet structure (see Appendices~B and~C).

Treating the parameter $\epsilon(x)$ as a profile-wide scaling amplitude for higher-order spatial corrections, the perturbation expansion for the mean velocity field takes the form:
\begin{equation} 
U(x,r) = U_c(x) \left[ f_U^{(0)}(r) + \epsilon(x) f_U^{(1)}(r) + \mathcal{O}(\epsilon^2) \right]. \label{eq:asymp_exp} 
\end{equation} 
Analogous expansions apply to the transverse velocity $V$, the Reynolds stresses, and all other statistical flow variables. To leading order, equation~(\ref{eq:asymp_exp}) reduces to $U(x,r) \approx U_c(x)f_U^{(0)}(r)$, which served as the basis for deriving the scaling laws in \S~3.2. 

Specifically, to determine the resulting leading-order radial distributions, the scaling laws from equations~(\ref{jslla})--(\ref{jsllg}) are substituted into the dimensionless balance equations~(\ref{zp3.1})--(\ref{zp3.5}). In the ensuing derivation, we drop the $(0)$ superscripts for brevity. For the radial mean velocity profile $f_V(r)$, we obtain:

\begin{equation}
    \frac{f_V}{b_u n_a} = r f_U - \left({\frac{2n_a+n_q}{2n_a}}\right) 
    \left(F_U - {\frac{1}{r}}\int_0^r F_U(s)\,ds \right),
    \label{trp1}
\end{equation}	
where $F_U (r)= \int_0^r f_U(s)\,ds$. The Reynolds shear stress profile to leading order is:
\begin{equation} 
    \frac{1}{b_u n_a}f_R =\left({\frac{2n_a+n_q}{2n_a}}\right)
    \left(F_U - {\frac{1}{r}}\int_0^r F_U(s)\,ds \right)f_U.
    \label{trp2}
\end{equation}

The dimensionless boundary conditions are:
\begin{eqnarray}
 \mbox{at $r=0$}:      &\quad f_U=1,& \quad f_V=0, \quad f_R=0,  \nonumber\\
 \mbox{at $r=\infty$}: &\quad f_U=0,& \quad f_R=0,   \quad f_{\Delta P}=0.  \label{trp4}
\end{eqnarray}

The pressure deficit is obtained from equation~(\ref{zp3.3}),
\begin{equation}
    f_{\Delta P}(r) = -f_P(r) \approx \gamma_{\Delta p} f_v^2.     \label{trp3}
\end{equation}	

Thus, if $f_U$ is known, $f_V$ can be calculated from (\ref{trp1}), $f_R$ from (\ref{trp2}), and $f_P$ from (\ref{trp3}).

Leading-order solutions for the jet profiles (\ref{trp1})--(\ref{trp3}) are obtained using a closure for the Reynolds shear stress. We employ an eddy-viscosity model, $R= -\overline{u'v'}=\nu_t \frac{\partial U}{\partial r}$, where the eddy viscosity is defined as:
\begin{equation}
  \nu_t = C^2 U_c b \frac{db}{dx}.   \label{est3}
\end{equation}

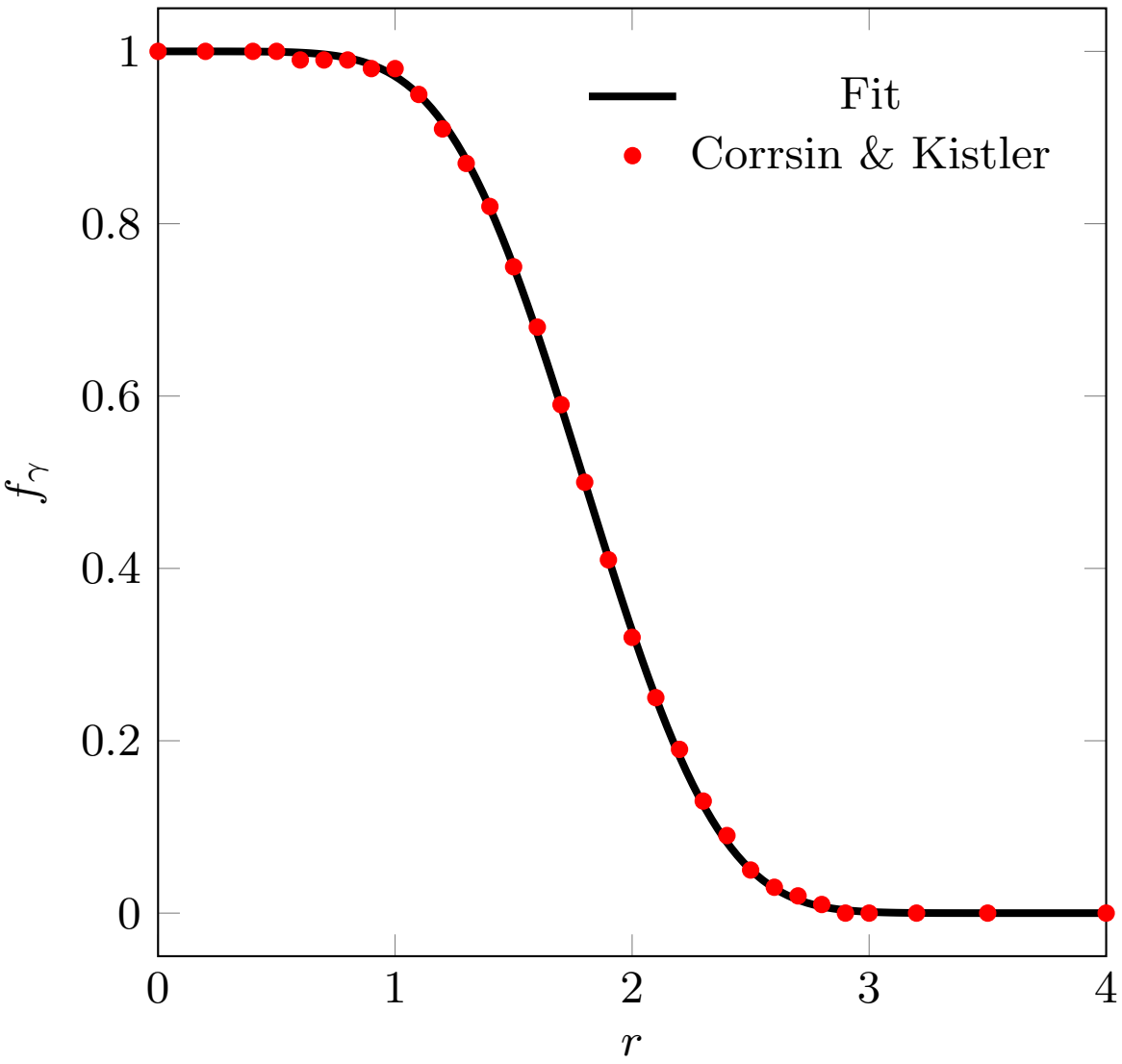
\begin{figure}
    \centering
    \begin{tikzpicture}
        \begin{axis} [
            width=0.6\textwidth,
            height=0.6\textwidth,
            xmin=0, xmax=4.0,       
            ymin=-0.05, ymax=1.05,
            xlabel={$r$},                     
            ylabel={$f_\gamma$},              
            title style={font=\small, yshift=-1ex},
            label style={font=\small},
            tick label style={font=\small},
            axis background/.style={fill=white},
            legend style={font=\footnotesize, at={(0.97,0.95)}, anchor=north east, draw=none, fill=none},
            declare function={
                erfc_approx(\x) = 0.5 * (1 - tanh(1.128379167 * \x + 0.170624 * \x^3));
            }
        ]
            \addplot[
                black,
                solid,
                line width=1.5pt,
                domain=0:4.0,
                samples=150
            ] {erfc_approx((x - 1.80) / (0.45 * sqrt(2)))};
            \addlegendentry{Fit}
            
            \addplot[
                only marks,
                mark=*,
                mark size=1.5pt,
                red
            ] coordinates {
                (0.00, 1.00) (0.20, 1.00) (0.40, 1.00) (0.50, 1.00) 
                (0.60, 0.99) (0.70, 0.99) (0.80, 0.99) (0.90, 0.98) 
                (1.00, 0.98) (1.10, 0.95) (1.20, 0.91) (1.30, 0.87) 
                (1.40, 0.82) (1.50, 0.75) (1.60, 0.68) (1.70, 0.59) 
                (1.80, 0.50) (1.90, 0.41) (2.00, 0.32) (2.10, 0.25) 
                (2.20, 0.19) (2.30, 0.13) (2.40, 0.09) (2.50, 0.05) 
                (2.60, 0.03) (2.70, 0.02) (2.80, 0.01) (2.90, 0.00) 
                (3.00, 0.00) (3.20, 0.00) (3.50, 0.00) (4.00, 0.00)
            };
            \addlegendentry{Corrsin \& Kistler}
        \end{axis}
    \end{tikzpicture}
    \caption{Cross-stream intermittency factor ($f_\gamma$) profile of a round jet as a function of the radial similarity variable $r = r^{\ast}/b^{\ast}$. Experimental measurements from \citet{COR55} (symbols) are compared against the analytical fit (black curve) utilized to weight the theoretical turbulence profiles. The theoretical curve shows near-perfect alignment with the experimental data points throughout the central shear zone, while the discrete filled red circles highlight the physical truncation of the turbulent boundary layer in the extreme outer tail ($r > 2.6$).}
    \label{fig:6}
\end{figure}

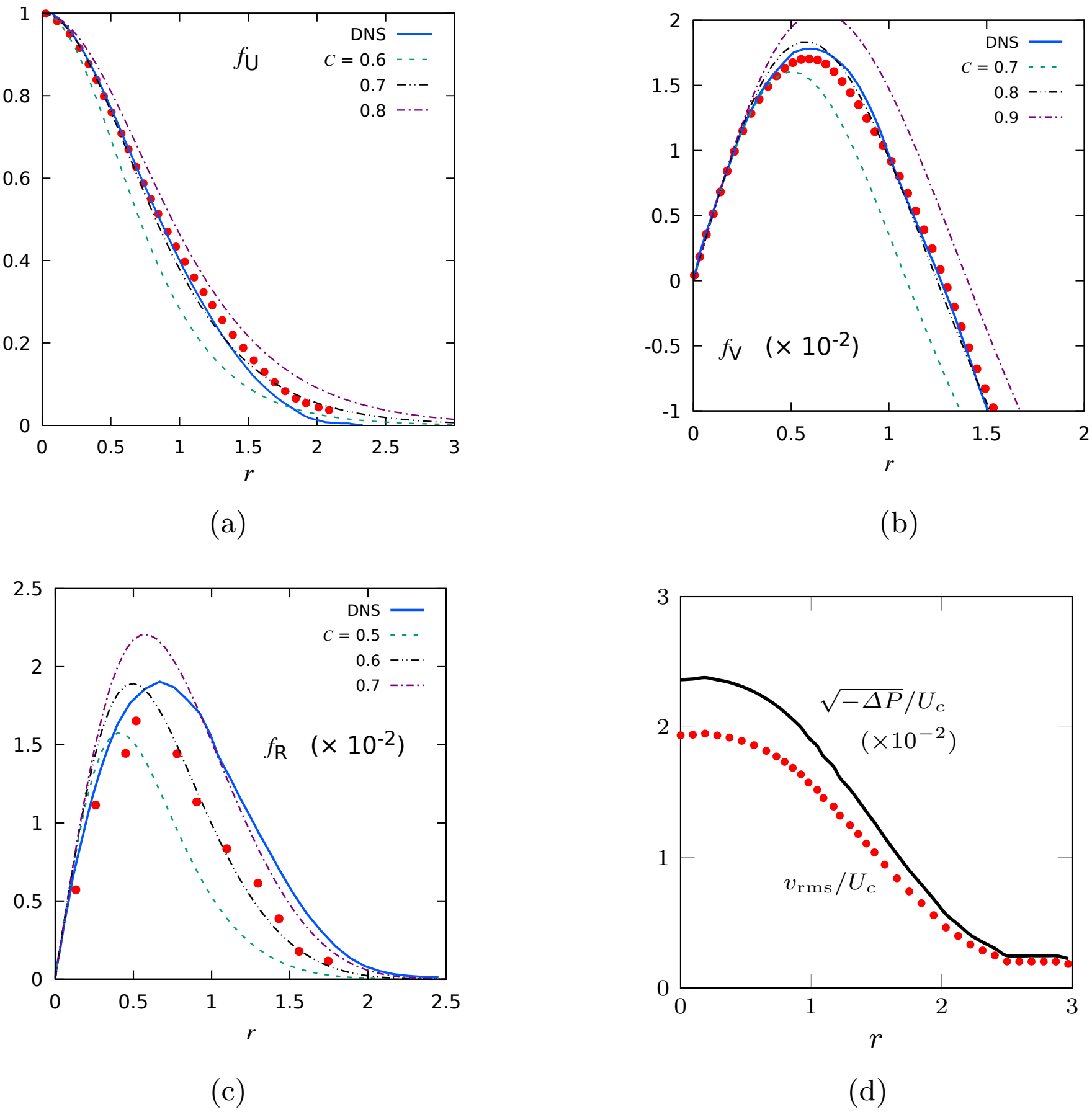
\begin{figure}
  \centering
  \begin{subfigure}[t]{0.47\textwidth}
    \centering
    \includegraphics[width=\linewidth,height=0.82\linewidth,keepaspectratio]{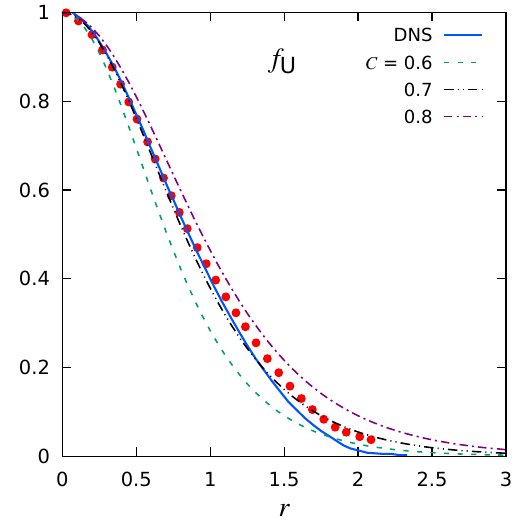}
    \caption{}
    \label{fig:7a}
  \end{subfigure}\hfill
  \begin{subfigure}[t]{0.47\textwidth}
    \hspace*{-0.7cm}
    \centering
    \includegraphics[width=\linewidth,height=0.82\linewidth,keepaspectratio]{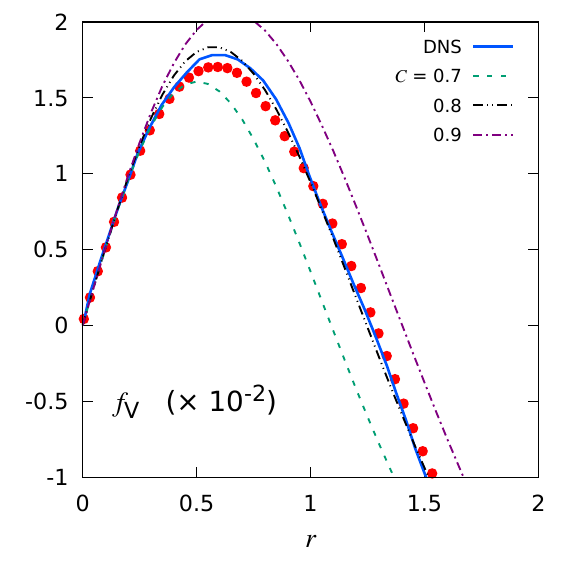}
    \caption{}
    \label{fig:7b}
  \end{subfigure}

  \vspace{0.8em}

  \begin{subfigure}[t]{0.47\textwidth}
    \centering
    \includegraphics[width=\linewidth,height=0.82\linewidth,keepaspectratio]{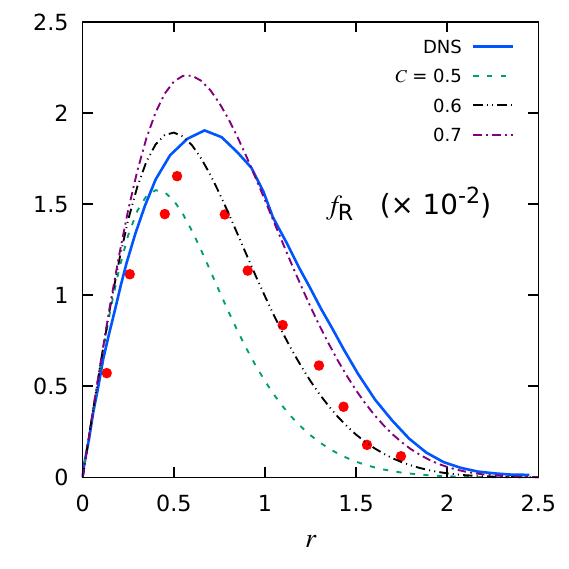}
    \caption{}
    \label{fig:7c}
  \end{subfigure}\hfill
  \begin{subfigure}[t]{0.52\textwidth}
    \centering
    \begin{tikzpicture}[xshift=1cm]
      \begin{axis}[
        width=0.82\linewidth,
        height=0.82\linewidth,
        xmin=0, xmax=3,
        ymin=0, ymax=3,
        xtick={0,1,2,3},
        ytick={0,1,2,3},
        tick pos=both,
        tick align=inside,
        line width=0.4pt,
        xlabel={$r$},
        label style={font=\small},
        tick label style={font=\sffamily\scriptsize}
      ]

        \node at (axis cs:1.75, 1.9) [anchor=center, font=\scriptsize] {$(\times 10^{-2})$};
        \node at (axis cs:1.55, 2.20) [anchor=center, font=\scriptsize] {$\sqrt{-\Delta P}/U_c$};
        \node at (axis cs:1.15, 0.80) [anchor=center, font=\scriptsize] {$v_{\mathrm{rms}}/U_c$};

        \addplot[
          only marks,
          mark=*,
          mark size=1.pt,
          draw=red,
          fill=red
        ] coordinates {
          (0.0004, 1.9368)
          (0.0940, 1.9415)
          (0.1876, 1.9504)
          (0.2813, 1.9361)
          (0.3750, 1.9200)
          (0.4688, 1.8945)
          (0.5626, 1.8613)
          (0.6564, 1.8180)
          (0.7346, 1.7746)
          (0.7972, 1.7331)
          (0.8598, 1.6875)
          (0.9224, 1.6375)
          (0.9798, 1.5750)
          (1.0476, 1.5190)
          (1.0947, 1.4561)
          (1.1729, 1.3904)
          (1.2200, 1.3215)
          (1.2982, 1.2487)
          (1.3608, 1.1802)
          (1.4234, 1.1075)
          (1.4860, 1.0398)
          (1.5642, 0.9455)
          (1.6581, 0.8408)
          (1.7519, 0.7399)
          (1.8457, 0.6503)
          (1.9394, 0.5585)
          (2.0332, 0.4636)
          (2.1269, 0.3992)
          (2.2206, 0.3329)
          (2.3143, 0.2882)
          (2.4080, 0.2493)
          (2.5016, 0.2032)
          (2.5953, 0.2030)
          (2.6889, 0.2028)
          (2.7826, 0.2026)
          (2.8762, 0.2024)
          (2.9699, 0.1842)
        };

        \addplot[
          smooth,
          color=black,
          line width=1.pt
        ] coordinates {
          (0.0004, 2.3629)
          (0.0940, 2.3687)
          (0.1876, 2.3795)
          (0.2813, 2.3621)
          (0.3750, 2.3424)
          (0.4688, 2.3113)
          (0.5626, 2.2708)
          (0.6564, 2.2179)
          (0.7346, 2.1650)
          (0.7972, 2.1144)
          (0.8598, 2.0588)
          (0.9224, 1.9977)
          (0.9798, 1.9216)
          (1.0476, 1.8532)
          (1.0947, 1.7765)
          (1.1729, 1.6963)
          (1.2200, 1.6122)
          (1.2982, 1.5234)
          (1.3608, 1.4398)
          (1.4234, 1.3512)
          (1.4860, 1.2686)
          (1.5642, 1.1536)
          (1.6581, 1.0258)
          (1.7519, 0.9027)
          (1.8457, 0.7933)
          (1.9394, 0.6814)
          (2.0332, 0.5656)
          (2.1269, 0.4871)
          (2.2206, 0.4061)
          (2.3143, 0.3516)
          (2.4080, 0.3042)
          (2.5016, 0.2480)
          (2.6889, 0.2475)
          (2.7826, 0.2472)
          (2.8762, 0.2470)
          (2.9699, 0.2248)
        };

      \end{axis}
    \end{tikzpicture}
    \caption{}
    \label{fig:7d}
  \end{subfigure}
\caption{Comparison of normalized radial profiles as a function of the similarity coordinate $r$: ($a$) mean streamwise velocity $f_U$; ($b$) mean radial velocity $f_V \times 10^{-2}$; ($c$) Reynolds shear stress $f_R \times 10^{-2}$; and ($d$) scaled r.m.s.\ radial fluctuations $v_{\mathrm{rms}}/U_c$ (red circles) from \citet{NGU2024} alongside the estimated pressure deficit $\sqrt{-\Delta P(r)}/U_c \approx 1.22(v_{\mathrm{rms}}/U_c)$ (solid black curve), both scaled by $10^{-2}$. In ($a$)--($c$), measurements from \citet{WF69} (red circles) and DNS data from \citet{NGU2024} (solid blue curves) are compared against leading-order analytical profiles (dashed curves) computed with $n_a = 1.30$, $n_q = 0.30$, and $b_u = 0.09$ for different values of the eddy-viscosity constant $C$ ($C = 0.6, 0.7, 0.8$ for $f_U$; $C = 0.7, 0.8, 0.9$ for $f_V$; $C = 0.5, 0.6, 0.7$ for $f_R$).}
  \label{fig:7}
\end{figure}

The velocity scale is the centerline mean velocity $U_c$, the length scale is the jet half-width $b$, and $C$ is a structural constant. This formulation yields a radially uniform eddy viscosity at any $x$. Although simple, this eddy-viscosity model captures the primary physical principles of our theory and produces exact analytic solutions. Using (\ref{est3}) in (\ref{trp2}) yields $f_R (r)= -b_u F_U''(r)$ and $F_U (r)=(1/N) \tanh(Nr)$, where $N=\frac{1}{2C} \sqrt{\frac{2n_a+n_q}{2n_a}}$. Hence, we obtain the leading-order solutions:
\begin{eqnarray}
    f_U  &\approx & {\rm sech}^2 (Nr),   \label {est4a}\\
    f_V  &\approx & b_u n_a \left[ r\ {\rm sech}^2 (Nr) -2C^2 N \tanh(Nr) 
                                +2C^2 \frac{\ln (\cosh(Nr))}{r} \right],  \label {est4b}\\
    f_R  &\approx & 2C^2 b_u n_a \left[ N\tanh(Nr) - \frac{\ln (\cosh(Nr))}{r} \right] {\rm sech}^2(Nr), \label {est4c}\\   
    f_P  &\approx & -\gamma_{\Delta p} f^2_v, \quad{\rm where}\quad\gamma_{\Delta p}=\mathcal{O}(1) . \label {est4d}
\end{eqnarray}

The model must also account for the intermittency, defined as the fraction of time that the flow is turbulent at any given point. While internal intermittency exists within the turbulent domain—reflecting the spatial patchiness of dissipation or enstrophy—the cross-stream intermittency profile $f_{\gamma}(r)$ measures the fractional time that the velocity field remains fully rotational at a given spatial location. To implement this leading-order correction, the continuous analytical turbulence distributions are weighted directly via multiplication with this localized profile. Figure~\ref{fig:6} tracks the spatial evolution of the intermittency factor $f_{\gamma}$ 
against the similarity variable $r$, mapping the empirical dataset from \citet{COR55}. 
The analytical profile (curve) exhibits good agreement with the experimental 
measurements (symbols) across the entire shear layer, accurately capturing the transition 
from fully turbulent core fluid ($f_{\gamma} \approx 1$ for $r \lesssim 1$) to fully irrotational 
ambient fluid ($f_{\gamma} \to 0$ for $r \gtrsim 2.8$).

Figure~\ref{fig:7} compares WF69's experimental data for $f_U$, $f_V$, and $f_R$ (symbols) against our theoretical solutions (curves) using $n_a = 1.30$, $n_q = 0.30$, and $b_u = 0.09$ (see table~\ref{tab:2}) for different values of the eddy-viscosity constant $C$. Note that for plotting visibility and cross-profile comparison, the radial mean velocity $f_V$ and the Reynolds shear stress $f_R$ are scaled by a factor of $10^{-2}$ on their respective axes. The theoretical profiles closely capture the general shapes and orders of magnitude observed in the data. The optimal fits are obtained with $C \approx 0.7$ for $f_U$, $C \approx 0.8$ for $f_V$, and $C \approx 0.6$ for $f_R$, placing the constant in the range $0.6 \le C \le 0.8$. Notably, the theoretical prediction of the Reynolds shear stress profile exhibits excellent agreement with the experimental data. This is significant because second-order turbulent stresses are governed by local cross-stream velocity gradients and turbulence transport, making them far more challenging to predict accurately with a simplified closure than the leading-order mean velocity field.

For broader comparison, figure~\ref{fig:7} also includes profiles from the recent DNS of a jet of length $L^* = 75D^*$ by \citet{NGU2024} at $Re = 3500$. While the DNS profiles for $f_U$ and $f_V$ match the experimental data well, the DNS Reynolds shear stress profile $f_R$ exhibits a noticeable departure; the peak value is elevated and shifted further from the centerline, resulting in an overall broader profile than the physical data. This is presumably because at lower Re the initial large scale structures interact to evolve slowly into the fully developed finer scale structures.

While WF69 did not measure the radial pressure distribution in the TRJ, we can estimate 
the static pressure deficit profile from the radial turbulence intensity $v_{\mathrm{rms}}(r)/U_c$ 
provided by the DNS of \citet{NGU2024}. Adopting the midpoint estimate $\gamma_{\Delta p} \approx 1.5$ 
(yielding $\sqrt{\gamma_{\Delta p}} \approx 1.22$) from the range $\gamma_{\Delta p} \approx 1.4\text{--}1.6$ 
established in the TPJ analysis of MH24, we obtain the scaling relationship 
$\sqrt{-\Delta P(r)} / U_c \approx 1.22(v_{\mathrm{rms}}(r)/U_c)$, with the resulting distribution 
shown in figure~\ref{fig:7d}. We note that because this pressure estimation relies on DNS turbulence statistics at $Re = 3500$, the resulting deficit profile inherits the broadening associated with low-Reynolds-number viscous effects; nevertheless, it provides a valuable leading-order approximation pending future high-Re experimental pressure measurements.


\section{Concluding discussion}
This work establishes a revised non-isobaric framework for high-Reynolds-number, incompressible turbulent round jets (TRJs), demonstrating that the classical isobaric boundary-layer approximation is untenable across the entire flow. Using Lie symmetry analysis, we derive a family of power-law scaling laws governed by non-universal exponents ($n_a \ne 1$, $n_q \ne 0$). While global self-preservation is restricted to strictly linear spreading ($n_a = 1$, $n_q = 0$), measurements consistently show superlinear growth within $1.125 \lesssim n_a \lesssim 1.30$, meaning that partially self-preserving (PSP), non-universal regimes govern jets in practice.

In this new framework, retaining streamwise transport and transverse normal-stress gradients alters the radial momentum balance at leading order from $\partial P/\partial r \approx 0$ to a balance driven by normal-stress gradients. This produces a persistent internal static-pressure deficit ($P(x, r) - P_\infty \approx -\gamma_{\Delta p}\,\overline{v'^2}$) that drives downstream growth of the total momentum flux, $J_T(x) \sim x^{n_q}$ with $0 < n_q \ll 1$ (shared by the mean-flow momentum flux $J_U(x)$), alongside superlinear spreading $b(x) \sim x^{n_a}$ with $n_a > 1$. Within a PSP regime, flow-variable decay exponents follow from the momentum-flux constraint (e.g., $n_U = n_a - n_q/2$), and the resulting leading-order similarity profiles capture both mean velocities and second-order Reynolds shear stress.

These dynamics give rise to intermediate-asymptotic PSP regimes over finite downstream windows (such as $60 \lesssim x \lesssim 200$), bounded below by the onset of second-order stress similarity and above by the breakdown of the boundary-layer approximation as radial inertia and superlinear spreading grow. Requiring downstream momentum-flux growth ($J_T(x) > J_T(0)$) provides a necessary physical consistency condition for future theoretical, experimental, and numerical studies of TRJs to satisfy.

Moreover, the upper breakdown scale $x_{\mathrm{max}}$---and hence the width of the observable PSP window---is highly sensitive to the spreading exponent $n_a$ through the inverse-power dependence $(2n_a - 2)^{-1}$: approaching the classical linear limit ($n_a \to 1^+$) pushes breakdown toward infinity ($x_{\mathrm{max}} \to \infty$), whereas stronger superlinear growth rapidly compresses $x_{\mathrm{max}}$ and narrows or eliminates the PSP regime (see appendix~B and appendix~C). Because $n_a$ is governed primarily by the surrounding facility and ambient environment (such as confinement and recirculating turbulent backflow), the onset and spatial extent of the PSP window are themselves sensitive to ambient conditions, as evidenced across the different experimental facilities compared in figure~\ref{fig:4}.

Our findings thus clarify the debate over far-field non-universality: asymptotic scaling exponents, turbulence intensity plateaus, and the observable PSP window are governed primarily by facility conditions---including geometry, confinement, and recirculating ambient turbulence---rather than universal constants. Together, superlinear spreading and pressure-deficit-driven momentum-flux growth define a distinct intermediate-asymptotic flow regime beyond classical jet theory.

The principal scaling exponents across the lower-bound ($n_a = 1.125$, $n_q = 0.05$), upper-bound ($n_a = 1.30$, $n_q = 0.30$), and classical ($n_a = 1.00$, $n_q = 0.00$) cases are summarized in table~\ref{tab:2} (and illustrated as functions of $n_a$ in figure~\ref{fig:5}), providing a compact reference for downstream decay and growth rates across $60 \lesssim x \lesssim 200$.

This non-isobaric framework motivates a new generation of high-accuracy studies to map, validate, and extend the intermediate-asymptotic regime and its physical bounds across turbulent jets. To test and exploit the predictive bounds established here ($1.125 \lesssim n_a \lesssim 1.30$, $0 < n_q \ll 1$), future experimental and numerical campaigns should employ substantially larger domains ($x > 200$) alongside non-intrusive measurements of internal static pressure, evolving mean momentum flux $J_U(x)$, and full Reynolds stress tensors. Comprehensive characterization of facility and ambient conditions---including domain confinement, turbulent backflow, and entraining flow vorticity---will be essential for diagnosing discrepancies and testing theoretical predictions.

Beyond turbulent jets, future work can examine how this non-isobaric framework informs related free-shear flows, with potential implications for industrial mixing and environmental or atmospheric turbulence.

\appendix
\setcounter{equation}{0}
\renewcommand{\theequation}{A.\arabic{equation}}
\section*{Appendix A. The turbulent kinetic energy}\label{app:TKE}

Although empirical datasets spanning the far field remain insufficient to fully validate all statistical measures associated with the turbulent kinetic energy (TKE), the partially self-preserving (PSP) framework enables the derivation of their governing scaling laws and similarity forms.

In dimensionless coordinates $x$ and $r$ (normalized by the reference length scale, with velocities scaled by the characteristic reference velocity), the steady transport equation for TKE is
\begin{equation}
  \begin{aligned}
    \underbrace{U\frac{\partial k}{\partial x}}_{\text{axial convection}}
    + \underbrace{V\frac{\partial k}{\partial r}}_{\text{radial convection}}
    &= \underbrace{-\frac{1}{r}\frac{\partial (rG)}{\partial r}}_{\text{turbulent diffusion}}
    \underbrace{-\overline{u'v'}\frac{\partial U}{\partial r}}_{\text{shear production}} \\
    &\quad \underbrace{-(\overline{u'^2}-\overline{v'^2})\frac{\partial U}{\partial x}}_{\text{axial production}}
    \underbrace{-\epsilon_v}_{\text{viscous dissipation}} \\
    &= T + P_{r,\text{sh}} + P_{r,\text{ax}} - \epsilon_v,
  \end{aligned}
  \label{trj_tke}
\end{equation}
where $\overline{u'^2}$, $\overline{v'^2}$, and $\overline{w'^2}$ denote the normal Reynolds stresses, $k = \frac{1}{2}(\overline{u'^2}+\overline{v'^2}+\overline{w'^2})$ is the TKE per unit density, and
\begin{equation}
  G = \overline{v'\left(\frac{u'^2+v'^2+w'^2}{2} + \frac{p'}{\rho}\right)}
\end{equation}
represents the transverse turbulent flux of kinetic energy and pressure work. On the right-hand side of \eqref{trj_tke}, $T = -\frac{1}{r}\frac{\partial (r G)}{\partial r}$ is the turbulent diffusion, $P_{r,\text{sh}} = -\overline{u'v'}\frac{\partial U}{\partial r}$ is the shear production, $P_{r,\text{ax}} = -(\overline{u'^2}-\overline{v'^2})\frac{\partial U}{\partial x}$ is the axial normal-stress production, and $\epsilon_v$ is the viscous dissipation rate.

Applying Lie symmetry analysis (LSA) under the PSP similarity framework with derivatives evaluated directly in the scaled coordinates $(x, r)$, separation of variables yields the longitudinal scaling laws for the TKE, flux, production, and dissipation terms:
\begin{align}
  k               &\approx x^{-2n_a+n_q} f_{k}(r), \label{jsllh} \\
  G               &\approx x^{-3n_a+\frac{3n_q}{2}} f_{G}(r), \label{jslli} \\
  P_{r,\text{ax}} &\approx x^{-1-3n_a+\frac{3n_q}{2}} f_{P,\text{ax}}(r), \label{jsllj} \\
  P_{r,\text{sh}} &\approx x^{-3n_a+\frac{3n_q}{2}} f_{P,\text{sh}}(r), \label{jsllj_sh} \\
  \epsilon_v      &\approx x^{-1-3n_a+\frac{3n_q}{2}} f_{\epsilon}(r). \label{jsllk}
\end{align}
Here $k \sim U_c^2 \sim x^{-2n_a+n_q}$ (with $n_U = n_a - \frac{1}{2}n_q$), $G \sim U_c^3 \sim x^{-3n_a+\frac{3n_q}{2}}$, $P_{r,\text{ax}}$ scales as $\mathcal{O}\!\left(x^{-1-3n_a+\frac{3n_q}{2}}\right)$ from $\frac{\partial U}{\partial x}$, and $P_{r,\text{sh}}$ scales as $x^{-3n_a+\frac{3n_q}{2}}$ under direct differentiation with respect to $r$, while $\epsilon_v$ is taken at the leading-order balance exponent $\mathcal{O}\!\left(x^{-1-3n_a+\frac{3n_q}{2}}\right)$ shared by the axial and radial convective terms $U\frac{\partial k}{\partial x}$ and $V\frac{\partial k}{\partial r}$.

Substituting these similarity forms into \eqref{trj_tke} yields the governing leading-order equation relating the radial shape functions:
\begin{equation}
  \left(\frac{f_V}{b_u n_a} - r f_U \right)\frac{\mathrm{d}f_k}{\mathrm{d}r} 
  - \left(\frac{2n_a-n_q}{n_a}\right)f_U f_k 
  = - \frac{1}{b_u n_a}\frac{1}{r}\frac{\mathrm{d}(r f_G)}{\mathrm{d}r} 
    + \frac{f_{P,\text{ax}} + f_{P,\text{sh}} - f_\epsilon}{n_a}. \label{trp5}
\end{equation}
Because distinct terms in the non-isobaric TKE budget carry slightly different downstream $x$-scalings when $n_a \ne 1$ or $n_q \ne 0$, \eqref{trp5} is interpreted as the leading-order similarity balance governing the radial shape functions across the intermediate-asymptotic regime ($60 \lesssim x \lesssim 200$). In the classical limit ($n_a = 1, n_q = 0$), the coefficient of $f_U f_k$ simplifies to $-2$ and the standard self-preserving TKE balance is recovered. Complete closure of \eqref{trp5} requires constitutive models or high-resolution data for the turbulent diffusion flux $f_G$ and viscous dissipation $f_\epsilon$, which remain a subject for future work.

\setcounter{equation}{0}
\renewcommand{\theequation}{B.\arabic{equation}}
\section*{Appendix B. Estimation of terms in the radial balance equation}\label{app:B}

To perform an order-of-magnitude analysis of the radial momentum balance, we evaluate the governing equations in the dimensionless scaled similarity coordinates $(x, r)$, where $x \equiv (x^* - x^*_0)/D^*$ and $r \equiv r^*/b^*(x^*)$. Under the partially self-preserving (PSP) scaling laws established in \S~3.2, the dimensionless variables scale as:
\begin{equation} 
\begin{aligned}
  U(x,r) &\sim x^{-n_a + \frac{n_q}{2}} f_U(r), \quad & V(x,r) &\sim x^{-1 + \frac{n_q}{2}} f_V(r), \\
  \overline{v'^2}(x,r) &\sim x^{-2n_a + n_q} f_{v^2}(r), \quad & R(x,r) &\sim x^{-1-n_a+n_q} f_R(r).
\end{aligned}
\label{eq:B_scalings}
\end{equation} 

In scaled coordinates $(x, r)$, the radial momentum equation is partitioned into four distinct components:
\begin{align} 
  A &\equiv -\frac{\partial(\overline{v'^2})}{\partial r} = \mathcal{O}\!\left(x^{-2n_a + n_q}\right) \frac{\mathrm{d}f_{v^2}}{\mathrm{d}r}, \label{eq:B_A} \\
  B &\equiv -\frac{\partial(UV - R)}{\partial x} = \mathcal{O}\!\left(x^{-n_a - 2 + n_q}\right) \mathcal{F}_B(r), \label{eq:B_B} \\
  C &\equiv -\frac{\overline{v'^2} - \overline{w'^2}}{r} = \mathcal{O}\!\left(x^{-2n_a + n_q}\right) \left( \frac{f_{v^2} - f_{w^2}}{r} \right), \label{eq:B_C} \\
  D &\equiv -\frac{\partial(V^2)}{\partial r} = \mathcal{O}\!\left(x^{-2 + n_q}\right) \frac{\mathrm{d}(f_V^2)}{\mathrm{d}r}, \label{eq:B_D} 
\end{align} 
where the radial similarity shape function $\mathcal{F}_B(r)$ associated with (\ref{jsl22}) is
\begin{equation}
  \mathcal{F}_B(r) \equiv \left(n_a + 1 - n_q\right)(f_U f_V - f_R) + n_a r \frac{\mathrm{d}(f_U f_V - f_R)}{\mathrm{d}r}.
  \label{eq:B_FB}
\end{equation}

Physically, these terms represent:
\begin{itemize}
  \item \textbf{Term $A$ (Primary Cross-Stream Turbulence Driver):} The radial gradient of normal stress $\overline{v'^2}$, which balances the internal static pressure deficit, $\partial P / \partial r \approx A$.
  \item \textbf{Term $B$ (Streamwise Transport Terms):} The axial gradients neglected in classical boundary-layer theory, comprising mean convective acceleration $\partial(UV)/\partial x$ and turbulent shear-stress transport $\partial R/\partial x$.
  \item \textbf{Term $C$ (Cross-Stream Stress Anisotropy):} The transverse normal-stress difference $(\overline{v'^2} - \overline{w'^2})/r$. By axisymmetry, $(f_{v^2} - f_{w^2}) \to 0$ as $\mathcal{O}(r^2)$ as $r \to 0$, keeping $C/A \ll 1$ near the jet axis. Because Term $C$ shares the same $x$-scaling as Term $A$ ($\mathcal{O}(x^0)$ relative ratio), it forms a permanent part of the leading-order transverse balance rather than a downstream perturbation.
  \item \textbf{Term $D$ (Radial Mean-Flow Inertia):} The radial convective acceleration of the mean entrainment flow, $-\partial(V^2)/\partial r$.
\end{itemize}

Evaluating the relative magnitude of the streamwise transport term $B$ and radial inertia $D$ against the primary radial driver $A$ across the shear layer ($r \sim 1$) yields:
\begin{align} 
  \frac{|B|}{|A|} &\sim \frac{\mathcal{O}\!\left(x^{-n_a - 2 + n_q}\right)}{\mathcal{O}\!\left(x^{-2n_a + n_q}\right)} = \mathcal{O}\!\left(x^{n_a - 2}\right), \label{eq:B_ratio_B} \\
  \frac{|D|}{|A|} &\sim \frac{\mathcal{O}\!\left(x^{-2 + n_q}\right)}{\mathcal{O}\!\left(x^{-2n_a + n_q}\right)} = \mathcal{O}\!\left(x^{2n_a - 2}\right) \left| \frac{\mathrm{d}(f_V^2)/\mathrm{d}r}{\mathrm{d}(f_{v^2})/\mathrm{d}r} \right|. \label{eq:B_ratio_DA} 
\end{align} 

These scaling ratios define the lower and upper bounds of the intermediate-asymptotic range:
\begin{enumerate}
  \item \textbf{The Lower Bound ($x_{\mathrm{psp}} \sim 60$):} The perturbation parameter $\epsilon(x)$ in (\ref{eq:eps_def}) measures departure from the dominant transverse balance. From (\ref{eq:B_ratio_B}), the streamwise transport terms decay downstream as:
  \begin{equation} 
    \epsilon(x) \equiv \mathcal{C}_B \, x^{n_a - 2}.
  \end{equation} 
  For superlinear spreading ($1 < n_a < 2$, with $n_a = 1.30$ at the upper bound), $n_a - 2 = -0.70 < 0$. Thus, $\epsilon(x)$ decreases monotonically downstream, reaching $\epsilon \le 0.05 \ll 1$ for $x \ge x_{\mathrm{psp}} \approx 60$, marking the onset of second-order similarity.

  \item \textbf{The Upper Bound ($x_{\mathrm{max}} \sim 200$):} Conversely, in the radial inertia ratio (\ref{eq:B_ratio_DA}), superlinear spreading ($n_a > 1$) gives a positive exponent: $2n_a - 2 = +0.60$ at $n_a = 1.30$. Consequently, $|D/A|$ grows downstream as radial mean inertia strengthens relative to the turbulent stress gradient, eventually breaking down the thin-shear-layer approximation when $|D/A| \sim 1$:
  \begin{equation} 
    \left|\frac{D}{A}\right| \sim \mathcal{C}_0 \, x^{2n_a - 2} \left| \frac{\mathrm{d}(f_V^2)/\mathrm{d}r}{\mathrm{d}(f_{v^2})/\mathrm{d}r} \right| \sim 1 
    \implies x_{\mathrm{max}} \sim \left[ \frac{1}{\mathcal{C}_0} \frac{\mathrm{d}(f_{v^2})/\mathrm{d}r}{\mathrm{d}(f_V^2)/\mathrm{d}r} \right]^{\frac{1}{2n_a - 2}}.
  \end{equation} 
\end{enumerate}

Because the radial entrainment velocity is small relative to turbulent fluctuations ($f_V^2 \ll f_{v^2}$), the ratio of shape-function derivatives is large ($[\mathrm{d}(f_{v^2})/\mathrm{d}r] / [\mathrm{d}(f_V^2)/\mathrm{d}r] \approx 25$, with $\mathcal{C}_0 \sim \mathcal{O}(1)$). In our theory, the breakdown location $x_{\mathrm{max}}$ therefore depends strongly on the spreading exponent $n_a$: approaching the classical linear limit ($n_a \to 1^+$) causes the exponent $1/(2n_a - 2)$ to diverge and pushes the breakdown scale toward infinity ($x_{\mathrm{max}} \to \infty$), whereas stronger superlinear growth compresses that scale rapidly. Specifically, at $n_a = 1.20$ ($1/(2n_a - 2) = 2.50$), breakdown is postponed to $x_{\mathrm{max}} \sim 3 \times 10^3$, well beyond typical laboratory domains; at our upper-bound value $n_a = 1.30$ ($1/(2n_a - 2) \approx 1.67$), it moves inward to $x_{\mathrm{max}} \sim 200$ (as evaluated in appendix~C); and for stronger spreading such as $n_a = 1.50$ ($1/(2n_a - 2) = 1.00$), the breakdown scale shrinks to $x_{\mathrm{max}} \sim 25 < x_{\mathrm{psp}}$, precluding the establishment of a partially self-preserving window.

This defines an intermediate-asymptotic window ($x_{\mathrm{psp}} \lesssim x \lesssim x_{\mathrm{max}}$) over which the non-isobaric boundary-layer formulation remains valid ($\epsilon \ll 1$ and $|D/A| \ll 1$). Beyond $x_{\mathrm{max}}$, radial mean inertia becomes $\mathcal{O}(1)$ and the flow departs from thin-jet behavior.

\setcounter{equation}{0}
\renewcommand{\theequation}{C.\arabic{equation}}
\section*{Appendix C. Analytical estimation of the spatial bounds $x_{\mathrm{psp}}$ and $x_{\mathrm{max}}$}\label{app:bounds}

The intermediate-asymptotic regime is bounded between an entry threshold $x_{\mathrm{psp}}$, where higher-order streamwise gradient perturbations become negligible, and an exit threshold $x_{\mathrm{max}}$, where superlinear spreading forces the breakdown of boundary-layer assumptions.

\subsection*{C.1. The lower bound $x_{\mathrm{psp}}$}
The perturbation parameter $\epsilon(x)$ in \eqref{eq:eps_def} gauges the neglected streamwise transport terms $B \equiv -\partial(UV - R)/\partial x$ against the leading radial normal-stress gradient $A \equiv -\partial(\overline{v'^2})/\partial r$ (see appendix~b). Evaluating $B$ and $A$ under the LSA similarity scalings in the dimensionless coordinates $(x, r)$ yields:
\begin{equation}
\epsilon(x) \equiv \frac{|B|}{|A|} \approx \mathcal{C}_B\, x^{n_a - 2},
\label{eq:C_eps}
\end{equation}
where $\mathcal{C}_B \sim \mathcal{O}(1)$ depends on cross-stream shape integrals. For the upper-bound superlinear spreading ($n_a = 1.30$), this ratio decays downstream as $\epsilon(x) \sim x^{-0.70}$, becoming small ($\epsilon \lesssim 0.05$) beyond the delayed similarity onset $x_{\mathrm{psp}} \approx 60$, where the radial stress--pressure balance $-\Delta P \approx \gamma_{\Delta p}\overline{v'^2}$ becomes dominant.

\subsection*{C.2. The upper bound $x_{\mathrm{max}}$}
The upper limit arises from the neglected mean radial inertia gradient $D \equiv -\partial(V^2)/\partial r$ compared to the primary turbulent stress gradient $A \equiv -\partial(\overline{v'^2})/\partial r$ (see appendix~b). In the dimensionless coordinates $(x, r)$, the ratio of these terms evolves downstream as:
\begin{equation}
\left|\frac{D}{A}\right| \approx \mathcal{C}_0\, x^{2n_a - 2} \left| \frac{\mathrm{d}(f_V^2)/\mathrm{d}r}{\mathrm{d}(f_{v^2})/\mathrm{d}r} \right|,
\label{eq:C_upper}
\end{equation}
where $\mathcal{C}_0 \sim \mathcal{O}(1)$ is a structural constant governed by the cross-stream shape-function derivatives. Across the active shear layer ($r \sim 1$), the ratio of shape-function derivatives is large ($[\mathrm{d}(f_{v^2})/\mathrm{d}r] / [\mathrm{d}(f_V^2)/\mathrm{d}r] \approx 25$), consistent with both physical experiments \citep{WF69} and DNS records \citep{NGU2024}. Because the jet spreads superlinearly ($n_a = 1.30$), the exponent $2n_a - 2 = +0.60$ is positive, causing the relative radial inertia to grow downstream. Setting $|D/A| \sim 1$ at breakdown yields:
\begin{equation}
x_{\mathrm{max}} \sim \left[ \frac{1}{\mathcal{C}_0} \left| \frac{\mathrm{d}(f_{v^2})/\mathrm{d}r}{\mathrm{d}(f_V^2)/\mathrm{d}r} \right| \right]^{\frac{1}{2n_a - 2}} \approx (25)^{\frac{1}{0.60}} \approx (25)^{1.67} \approx 214 \sim 200.
\label{eq:C_xmax_eval}
\end{equation}
This theoretical estimate predicts an upper bound $x_{\mathrm{max}} \sim 200$, where the boundary-layer approximation breaks down.

\setcounter{equation}{0}
\renewcommand{\theequation}{D.\arabic{equation}}
\section*{Appendix D. Evaluation of Panchapakesan \& Lumley (1993) data}\label{app:PL93}

\begin{figure}
  \centering
  \begin{subfigure}[b]{0.44\textwidth}
    \centering
    \includegraphics[width=\linewidth]{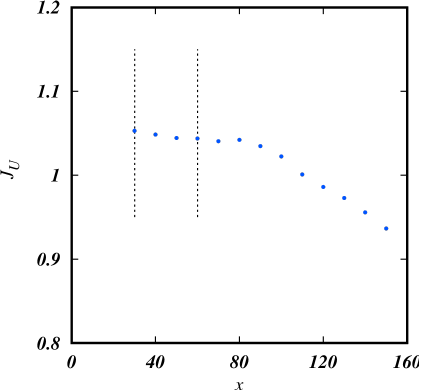}
    \caption{}
    \label{fig:9a}
  \end{subfigure} 
  \hspace{0.5cm}
  \begin{subfigure}[b]{0.41\textwidth}
    \centering
    \includegraphics[width=\linewidth]{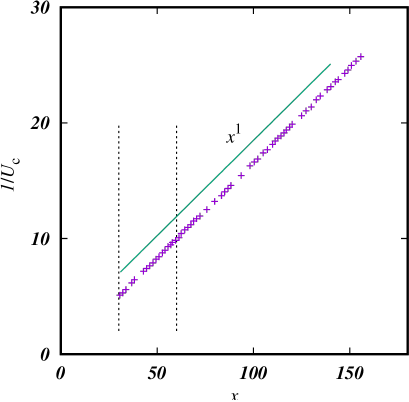}
    \caption{}
    \label{fig:9b}
  \end{subfigure}

  \vspace{0.5cm} 

  \begin{subfigure}[b]{0.44\textwidth}
    \centering
    \includegraphics[width=\linewidth]{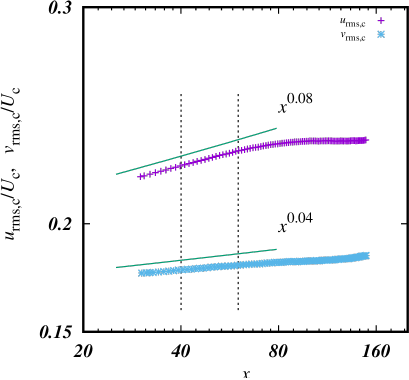}
    \caption{}
    \label{fig:9c}
  \end{subfigure}

\caption{Experimental data (symbols) from \citet{PL93} plotted against the scaled streamwise coordinate $x = x^*/D^*$: (a)~momentum flux of the mean flow $J_U$; (b)~inverse centerline mean velocity $1/U_c$ shown alongside a linear scaling reference ($x^1$); and (c)~centerline turbulent intensity ratios $u_{\mathrm{rms},c}/U_c$ (purple crosses) and $v_{\mathrm{rms},c}/U_c$ (blue squares) shown alongside power-law reference curves ($x^{0.08}$ and $x^{0.04}$). Vertical dashed lines indicate downstream reference stations at $x=30$ and $60$.}
  \label{fig:9}
\end{figure}

Figure~\ref{fig:9} shows plots of (a)~$J_U(x)$, (b)~$1/U_c$, and (c)~the centerline turbulent intensity ratios $u_{\mathrm{rms},c}/U_c$ and $v_{\mathrm{rms},c}/U_c$ against the scaled streamwise coordinate $x = x^*/D^*$ from the experimental study of \citet{PL93}, where $u_{\mathrm{rms},c} = \sqrt{\overline{u^{\prime2}}}(x,r=0)$ and $v_{\mathrm{rms},c} = \sqrt{\overline{v^{\prime2}}}(x,r=0)$ denote the centerline r.m.s. velocity fluctuations. As seen in figure~\ref{fig:9}(a), the normalized momentum flux $J_U \approx 1.05$ remains approximately constant over $20 < x < 80$, but then declines sharply for $x > 80$, eventually falling below unity. This is physically untenable, as it contradicts the momentum-flux growth established in section~2.

This unphysical decay suggests that the far-field measurements are subject to systematic measurement or integration artifacts. Crucially, $J_U$ was not measured directly, but was obtained from a radial integral approximating the momentum flux:
\begin{equation}
  J_U(x) \approx \frac{2}{R_0^2 U_0^2}\int_0^\infty \left[ U^2 + \overline{u^{\prime2}} - \frac{1}{2}\left(\overline{v^{\prime2}} + \overline{w^{\prime2}}\right)\right] r \,\mathrm{d}r. \label{eq:PL_JU}
\end{equation}
This classical substitution for the radial pressure deficit, $P(x,r) - P_\infty \approx -\frac{1}{2}\rho(\overline{v^{\prime2}} + \overline{w^{\prime2}})$ (in dimensionless form with unit density), relies on local transverse isotropy ($\overline{v^{\prime2}} \approx \overline{w^{\prime2}}$) and neglects both axial turbulence transport and mean radial convective acceleration (terms $B$ and $D$ evaluated in appendix~b). Because these approximations degrade downstream in superlinear spreading regimes, the integral is subject to cumulative uncertainty. Plots of this integral across radial stations appear in figure~6 of \citet{PL93}, from which $J_U(x)$ is evaluated as $r \to \infty$ and shown in figure~\ref{fig:9}(a).

Furthermore, as shown in figure~\ref{fig:9}(b), the inverse centerline velocity $1/U_c$ follows classical linear scaling ($\sim x$) over the measured range. In figure~\ref{fig:9}(c), $u_{\mathrm{rms},c}/U_c$ and $v_{\mathrm{rms},c}/U_c$ vary weakly before plateauing for $x > 80$. While this downstream saturation is qualitatively consistent with asymptotic constancy in our partially self-preserving framework, the unphysical momentum-flux decay, reliance on an approximate radial pressure substitution, and potential far-field smoothing effects complicate quantitative validation. To maintain rigor, we exclude this dataset from our primary scaling analysis while noting its qualitative alignment.

\section*{ACKNOWLEDGEMENTS}

Conflict of Interest: The authors report no conflict of interest.

\section*{DATA AVAILABILITY}

The data that support the findings of this study are available within the article.

\end{document}